\documentclass[aps,11pt,twoside,notitlepage,superscriptaddress]{revtex4-2}

\usepackage{graphicx,epic,eepic,epsfig,amsmath,amsfonts,latexsym,amssymb,enumerate}
\usepackage{hhline}
\usepackage[mathscr]{eucal}
\usepackage[dvipsnames]{xcolor}
\usepackage{booktabs,multirow,tabularx,threeparttable,colortbl,arydshln,array}
\usepackage[colorlinks,
            linkcolor=blue,
            anchorcolor=blue,
            citecolor=red,
            ]{hyperref}

\def\squareforqed{\hbox{\rlap{$\sqcap$}$\sqcup$}}
\def\qed{\ifmmode\squareforqed\else{\unskip\nobreak\hfil
\penalty50\hskip1em\null\nobreak\hfil\squareforqed
\parfillskip=0pt\finalhyphendemerits=0\endgraf}\fi}
\def\endenv{\ifmmode\;\else{\unskip\nobreak\hfil
\penalty50\hskip1em\null\nobreak\hfil\;
\parfillskip=0pt\finalhyphendemerits=0\endgraf}\fi}

\newtheorem{theorem}{Theorem}

\newtheorem{corollary}[theorem]{Corollary}

\newtheorem{definition}[theorem]{Definition}

\newtheorem{lemma}[theorem]{Lemma}

\newtheorem{proposition}[theorem]{Proposition}
\newtheorem{remark}[theorem]{Remark}

\newenvironment{proof}[1][Proof]{\noindent\textbf{Proof.} }{\hfill\qed}
\newenvironment{proofof}[1][Proof]{\noindent\textbf{Proof~#1.} }{\hfill\qed}

\newcommand{\nc}{\newcommand}
\nc{\rnc}{\renewcommand}
\nc{\beq}{\begin{equation}}
\nc{\eeq}{\end{equation}}
\nc{\bsp}{\begin{split}}
\nc{\esp}{\end{split}}
\nc{\beqa}{\begin{eqnarray}}
\nc{\eeqa}{\end{eqnarray}}
\nc{\lbar}[1]{\overline{#1}}
\nc{\ket}[1]{|#1\rangle}
\nc{\bra}[1]{\langle#1|}
\nc{\braket}[2]{\langle #1 | #2 \rangle}
\nc{\ketbra}[2]{|#1\rangle\!\langle#2|}
\nc{\proj}[1]{| #1\rangle\!\langle #1 |}
\nc{\avg}[1]{\langle#1\rangle}
\nc{\Rank}{\operatorname{Rank}}
\nc{\smfrac}[2]{\mbox{$\frac{#1}{#2}$}}
\nc{\tr}{\operatorname{Tr}}
\nc{\ox}{\otimes}
\nc{\dg}{\dagger}
\nc{\dn}{\downarrow}
\nc{\supp}{{\operatorname{supp}}}
\nc{\qsupp}{{\operatorname{qsupp}}}
\nc{\var}{\operatorname{var}}
\nc{\rar}{\rightarrow}
\nc{\lrar}{\longrightarrow}
\nc{\polylog}{\operatorname{polylog}}
\nc{\1}{{\openone}}
\nc{\id}{{\operatorname{id}}}
\nc{\<}{\langle}
\nc{\Hom}[2]{\mbox{Hom}(\CC^{#1},\CC^{#2})}
\nc{\rU}{\mbox{U}}
\nc{\mc}{\mathcal}
\nc{\mscr}{\mathscr}
\nc{\M}{\mathsf{M}}
\nc{\X}{\mathsf{X}}
\nc{\Y}{\mathsf{Y}}
\nc{\A}{\mathsf{A}}
\nc{\B}{\mathsf{B}}
\nc{\C}{\mathsf{C}}
\nc{\D}{\mathsf{D}}
\nc{\E}{\mathsf{E}}
\nc{\U}{\mathsf{U}}
\nc{\V}{\mathsf{V}}
\nc{\R}{\mathsf{R}}

\begin{document}

\title{Strong converse exponent of quantum information decoupling}

\author{Yongsheng Yao}
\affiliation{Department Mathematik/Informatik--Abteilung Informatik,\protect\\ Universit\"at zu K\"oln, Albertus-Magnus-Platz, 50923 K\"oln, Germany}

\date{\today}

\begin{abstract}
Quantum information decoupling is a fundamental technique underlying a wide range of quantum information processing tasks. In this work, we establish the exact strong converse exponents of both quantum information decoupling and catalytic quantum information decoupling. We initially characterize these exponents in terms of a regularized  R\'enyi information quantity. We subsequently observe that this quantity coincides with the club-sandwiched R\'enyi mutual information introduced in an independent and concurrent work by George et al., thereby obtaining a single-letter characterization of the strong converse exponents. To establish our main results, we also introduce a new family of club Log-Euclidean R\'enyi mutual informations, which plays a key role in our analysis. These R\'enyi information quantities appearing in our characterization are of independent interest and may find further applications in quantum information theory. We also leverage our main results to derive exact expressions for the strong converse exponents of partially smoothed mutual max-information and quantum state merging.

\end{abstract}

\maketitle

\section{Introduction}

Consider a bipartite quantum state $\rho_{RA}$. Quantum information decoupling is the task of eliminating correlations between systems $R$ and $A$ by performing suitable quantum operations on system $A$ alone. More precisely, this is achieved by applying an isometry $V_{A\rightarrow\widetilde{A}\bar{A}}$ to system $A$, followed by tracing out the subsystem $\widetilde{A}$, such that the resulting state approximates a product state. Quantum information decoupling serves as a fundamental tool in quantum information theory, underpinning the construction of various important quantum protocols and coding theorems, including quantum state merging~\cite{Li_2024,Horodecki_2006,berta2009singleshotquantumstatemerging}, entanglement distillation~\cite{Devetak_2005,Buscemi_2010}, quantum channel coding~\cite{Dupuis_2009,Dupuis_2010,dupuis2010decouplingapproachquantuminformation}, and quantum channel simulation~\cite{Berta_2011,Li_2025,Bennett_2014}. Its significance also extends beyond quantum information theory, with applications in diverse areas, ranging from quantum thermodynamics~\cite{Brand_o_2013,Brand_o_2014,del_Rio_2016,Rio_2011} to the study of black hole radiation~\cite{Hayden_2007,Braunstein_2007,Br_dler_2016}.

The performance of quantum information decoupling is quantified by the distance between the resulting state and the set of ideal product states. Depending on whether the marginal state of the reference system $R$ is preserved, two distinct notions of decoupling performance can be considered: in the first, the marginal state on $R$ remains unchanged throughout the decoupling process, whereas in the second, it is allowed to differ from the original one.

To further enhance the decoupling performance, one can introduce an auxiliary system $A'$ as a catalyst into the decoupling process. This setting is referred to as catalytic quantum information decoupling.
Significant results have been established in the catalytic setting. In~\cite{Majenz_2017}, Majenz et al obtained a tight one-shot characterization of the decoupling performance according to the second notion, thereby recovering the exact second-order asymptotics. Subsequently, Li and Yao~\cite{li2024operationalinterpretationsandwichedrenyi,Li_2024} investigated the large-deviation behavior of catalytic quantum information decoupling, establishing exact error exponents for both notions of decoupling performance, as well as the exact strong converse exponent for the second. These results establish a comprehensive characterization of the finer asymptotic behavior under the second notion. In contrast, the corresponding analysis for the first notion remains largely unexplored.

The first notion is particularly relevant from an operational perspective, as the reference system $R$ is inaccessible to the party performing the decoupling operation. Consequently, its marginal state therefore remains invariant. Moreover, through Uhlmann's theorem, many fundamental quantum information processing protocols can be formulated in terms of quantum information decoupling under this notion. As a result, establishing a finer asymptotic characterization of quantum information decoupling under the first notion is not only of independent theoretical interest but also sheds light on the asymptotic performances of a broader range of quantum information processing tasks.

In this work, we address this problem by investigating the strong converse exponents of quantum information decoupling. We establish the exact strong converse exponents for both quantum information decoupling and catalytic quantum information decoupling. More specifically, these exponents admit an explicit characterization in terms of a family of  R\'enyi information quantities,~($I_{\alpha,n}^{\lambda,*}(R:A)_\rho$)~(see Eq.~(\ref{equ:clubdef}) for its definition), as follows:
\begin{equation}
\lim_{n \rightarrow \infty}   \sup_{\alpha\in(\frac{1}{2},1)}\frac{1-\alpha}{\alpha} \{\frac{1}{n}I^{\frac{1-2\alpha}{1-\alpha},*}_{\alpha,n}(R:A)_\rho-2r  \}.
\end{equation}
As further applications of our main results, we establish the exact strong converse exponents of partially smoothed mutual max-information and quantum state merging.

A key ingredient in establishing the achievability part of our main result is a newly introduced club Log-Euclidean R\'enyi mutual information, for which we derive a variational expression. Building on this characterization, we adapt techniques previously developed for analyzing the strong converse exponents of various quantum information processing tasks~\cite{Mosonyi_2017,li2024operationalinterpretationsandwichedrenyi,Li_2024strong,berta2025strongconverseexponentquantum,berta2026strongconverseexponentquantum,berta2025strongconverseexponentspartially,rubboli2026strongconverseexponentcomposable,oufkir2025strongconverseexponentchannel} to establish the desired achievability bounds in our setting. On the other hand, the optimality part relies primarily on a tight characterization of the decoupling performance in terms of the partially smoothed mutual max-information, together with several technical applications of operator inequalities,

\emph{Note added.}  After completing this work, we became aware of an independent and concurrent work by George et al.~\cite{george2026renyiquantumconditionalmutual}, which establishes a single-letter characterization of the strong converse exponent of  quantum state merging in terms of a club-sandwiched R\'enyi mutual information. Their result provides a particularly elegant variational characterization for the corresponding strong converse exponent. We subsequently showed that the regularized information quantity appearing in our main theorem coincides with their single-letter quantity. Consequently, our characterization of the strong converse exponents of quantum information decoupling and catalytic quantum information decoupling can also be expressed in their single-letter form. We establish this equivalence in Remark~\ref{rem:relation}.

The remainder of this paper is organized as follows. In Section~\ref{sec:preliminary}, we review some preliminaries from quantum information theory. In Section~\ref{sec:problem}, we formulate the main problems, present our main results, and provide their proofs. In Section~\ref{sec:application}, we discuss applications of our results to the study of the strong converse exponents of partially smoothed mutual max-information and quantum state merging. Finally, Section~\ref{sec:conclu} concludes the paper with some further discussion.

\section{Preliminaries}
\label{sec:preliminary}

\subsection{Notation}

In quantum information theory, every physical system is associated with a finite-dimensional Hilbert space $\mathcal{H}$. We denote by $\mc{L}(\mc{H})$ the space of linear operators on $\mc{H}$, and by $\mc{P}(\mc{H})$ the set of the  positive semi-definite  operators  on $\mc{H}$. The set of quantum states on $\mc{H}$ is denoted by $\mathcal{S}(\mc{H})$. We use $|\mc{H}|$ to denote the dimension of $\mc{H}$, and $I_{\mc{H}}$ to denote the identity operator on $\mc{H}$. When $\mc{H}$ is associated with a system $A$, we also use the shorthand notations $\mc{L}(A)$, $\mc{P}(A)$, $\mathcal{S}(A)$, $|A|$ and $I_{A}$, respectively. The support of an operator $X$ is denoted by $\supp(X)$.

The purified distance between two quantum states $\rho, \sigma \in \mc{S}(\mc{H})$ is defined as
\[
P(\rho,\sigma):=\sqrt{1-F^2(\rho,\sigma)},
\]
where $F(\rho,\sigma):=\|\sqrt{\rho}\sqrt{\sigma}\|_1$ denotes the fidelity between $\rho$ and $\sigma$. The trace distance between $\rho$ and $\sigma$ is defined as
\[
d(\rho,\sigma):=\frac{1}{2}\|\rho-\sigma\|_1.
\]

A quantum channel $\mc{N}_{A \rightarrow B}$ is a completely positive and trace-preserving linear map from $\mc{L}(A)$ to $\mc{L}(B)$.  For a self-adjoint operator $H$ with spectral projections $P_1, \ldots, P_r$, the associated pinching map $\mathcal{E}_H$ is defined by
\[
\mathcal{E}_A : X\mapsto\sum_{i=1}^r P_i X P_i.
\]
The pinching inequality~\cite{Hayashi_2002} states that, for any $\sigma \in \mathcal{P}(\mathcal{H})$, 
\begin{equation}
\sigma \leq v(H) \mathcal{E}_H(\sigma),
\end{equation}
where $v(H)$ denotes the number of different eigenvalues of $H$.

For $S_n$ being the symmetric group of the permutations of $n$ elements, we define  the set of symmetric states on $A^n$ as
\beq
\mc{S}_{\rm{sym}}(A^n):=\left\{\sigma_{A^n} \in \mc{S}(A^n)~|~
W^{\pi}_{A^n} \sigma_{A^n}W^{\pi * }_{A^n}=\sigma_{A^n}, \ \forall\ \pi \in S_n\right\}.
\eeq
where $W^{\pi}_{A^n}: \ket{\psi_1} \ox \ldots \ox \ket{\psi_n}
\mapsto  \ket{\psi_{\pi^{-1}(1)}} \ox \ldots \ox \ket{\psi_{\pi^{-1}(n)}}$ is the natural representation of $\pi \in S_n$. There exists a universal symmetric state that dominates every symmetric state on $A^n$.  Two different constructions of such a state were given in~\cite{Hayashi_2009} and~\cite{Christandl_2009}. Further details can be found in~\cite[Lemma 1]{Hayashi_2016} and~\cite[Appendix A]{Mosonyi_2017}. We summarize the relevant property in the following lemma.

\begin{lemma}
\label{lem:sym}
For a finite-dimensional system $A$ and any $n\in\mathbb{N}$, there exists a  symmetric state $\sigma_{A^n}^u \in \mc{S}_{\rm{sym}}(A^n)$ such that every symmetric state $\sigma_{A^n} \in \mc{S}_{\rm{sym}}(A^n)$ is dominated as
\begin{equation}
\sigma_{A^n} \leq v_{n,|A|}\sigma_{A^n}^u,
\end{equation}
where $v_{n,|A|} \leq (n+1)^{\frac{(|A|+2)(|A|-1)}{2}}$ is a polynomial of $n$. The number of distinct eigenvalues of $\sigma_{A^n}^u$ is upper bounded by $v_{n,|A|}$ as well.
\end{lemma}


\subsection{Quantum entropies}

For $\rho , \sigma \in \mc{P}(\mc{H})$, the quantum relative
entropy of $\rho$ and $\sigma$ is defined as~\cite{Umegaki1954conditional}
\begin{equation}
D(\rho\|\sigma):= \begin{cases}
\tr(\rho(\log\rho-\log\sigma)) & \text{ if }\supp(\rho)\subseteq\supp(\sigma), \\
+\infty                        & \text{ otherwise.}
                  \end{cases}
\end{equation}
For a bipartite state $\rho_{AB} \in \mc{S}(AB)$, the quantum mutual information of $\rho_{AB}$ is defined as 
\begin{align}
I(A:B)_\rho:=\min_{\sigma_B \in \mc{S}(B)} D(\rho_{AB} \| \rho_A \ox \sigma_B).
\end{align}

In this work, we introduce a new type of club Log-Euclidean R\'enyi mutual information and a family of R\'enyi information quantities. These quantities play a central role in establishing and characterizing the strong converse exponents of quantum information decoupling. We formally define them as follows.

\begin{definition}
    For any $\rho_{RA}\in \mc{S}(RA)$, $\alpha \in (0,1)$, $\lambda<0$ and $m \geq 2$, the club Log-Euclidean R\'enyi mutual information and the $m$-block  R\'enyi information quantity are defined, respectively, as
\begin{align}
    &I_\alpha^{\lambda,\flat}(R:A)_\rho:=\sup_{\sigma_{A}\in \mc{S}(A),\sigma_R\in \mc{S}(R)}\inf_{\eta_A \in \mc{S}(A)} \\
    &\frac{1}{\alpha-1}\log \tr \Pi_{\rho_{RA}} e^{\alpha\log \rho_{RA}+\lambda(1-\alpha)\Pi_{\rho_{RA}}(\log\sigma_R\otimes \sigma_A)\Pi_{\rho_{RA}}+(1-\lambda)(1-\alpha)\Pi_{\rho_{RA}}(\log \rho_R\otimes\eta_A)\Pi_{\rho_{RA}}}, \\
    &I_{\alpha,m}^{\lambda,*}(R:A)_\rho:=\frac{1}{\alpha-1} \log Q_{\alpha,m}^{\lambda,*}(\rho_{RA}) \label{equ:clubdef},
\end{align}
    where $\Pi_{\rho_{RA}}$ is the projection onto the support space of $\rho_{RA}$, and 
    \begin{equation}
        \begin{split}
           & Q_{\alpha,m}^{\lambda,*}(\rho_{RA})\\
            := &\tr \left\{(\sigma_{R^m}^u\otimes \sigma_{A^m}^u)^{\frac{\lambda(1-\alpha)}{2\alpha}}(\rho_R^{\otimes m} \otimes \sigma_{A^m}^u)^{\frac{(1-\lambda)(1-\alpha)}{2\alpha}}\rho_{RA}^{\otimes m}(\rho_R^{\otimes m} \otimes \sigma_{A^m}^u)^{\frac{(1-\lambda)(1-\alpha)}{2\alpha}}(\sigma_{R^m}^u\otimes \sigma_{A^m}^u)^{\frac{\lambda(1-\alpha)}{2\alpha}}\right\}^\alpha.
        \end{split}
    \end{equation}
\end{definition}

\begin{remark}
    The quantity $Q_{\alpha,m}^{\lambda,*}(\rho_{RA})$ defined above can be viewed as a particular instance of the trivariate trace functional introduced in~\cite[Definition~2.1]{rubboli2026quantumconditionalentropiesconvex}. More precisely, it is obtained by setting $z=\alpha$ and making the substitutions
\[
\rho \longmapsto \rho_{RA}^{\otimes m},~
\tau \longmapsto \rho_R^{\otimes m}\otimes\sigma_{A^m}^{u},~
\sigma\longmapsto \sigma_{R^m}^{u}\otimes\sigma_{A^m}^{u}
\]
in the definition of the trivariate trace functional.
\end{remark}

The club Log-Euclidean Rényi mutual information admits the following variational characterization.
\begin{proposition}
\label{prop:varlog}
    For any $\rho_{RA}\in \mc{S}(RA)$, $\alpha \in (0,1)$ and $\lambda<0$, we have 
    \begin{equation}
        I_\alpha^{\lambda, \flat}(R:A)_\rho=\inf_{\tau_{RA}\in \mc{S}(RA)}\{ \frac{\alpha}{1-\alpha}D(\tau_{RA}\|\rho_{RA})+(1-\lambda)D(\tau_R\|\rho_R)+I(R:A)_\tau           \}.
    \end{equation}
\end{proposition}

\begin{proof}
The variational expression follows from the Gibbs variational principle, together with the definition of quantum mutual information.
    \begin{equation}
        \begin{split}
             &I_\alpha^{\lambda,\flat}(R:A)_\rho \\
        =&  \sup_{\sigma_{A} \in \mc{S}(A),\sigma_R \in \mc{S}(R)}\inf_{\eta_A \in \mc{S}(A)}\inf_{\tau_{RA} \in \mc{S}(RA)} \frac{1}{1-\alpha} \big\{\tr\tau_{RA}\log\tau_{RA} -\tr 
    \tau_{RA}(\alpha\log \rho_{RA}\\
    &+\lambda(1-\alpha)\log\sigma_R\otimes \sigma_A+(1-\lambda)(1-\alpha)\log \rho_R\otimes\eta_A)\big\}  \\
        =& \sup_{\sigma_{A} \in \mc{S}(A),\sigma_R \in \mc{S}(R)}\inf_{\eta_A \in \mc{S}(A)}\inf_{\tau_{RA} \in \mc{S}(RA)} \frac{1}{1-\alpha} \big\{\alpha D(\tau_{RA}\|\rho_{RA})\\
        &+\lambda(1-\alpha)D(\tau_{RA}\|\sigma_R\otimes \sigma_A)+(1-\lambda)(1-\alpha)D(\tau_{RA}\|\rho_{R}\otimes \eta_A)\}\\
        =&\inf_{\tau_{RA}\in \mc{S}(RA)}\{ \frac{\alpha}{1-\alpha}D(\tau_{RA}\|\rho_{RA})+(1-\lambda)D(\tau_R\|\rho_R)+I(R:A)_\tau           \}.
        \end{split}
    \end{equation}
\end{proof}

\section{Problems and main results}

\label{sec:problem}

For a bipartite state $\rho_{RA}$ shared between Alice and a referee, quantum information decoupling aims to transform this state into one in which  $R$ is approximately uncorrelated with Alice's remaining system, by means of local operations on $A$.  More specifically, a decoupling protocol consists of applying an isometry
$V: \mc{H}_A \rightarrow \mc{H}_{\bar{A}} \otimes \mc{H}_{\tilde{A}}$ to system $A$, followed by discarding the subsystem $\tilde{A}$. We refer to such a protocol as a decoupling scheme, denoted by
\[
\mc{D}:=\{V:  \mc{H}_A \rightarrow \mc{H}_{\bar{A}} \otimes \mc{H}_{\tilde{A}} , \tr_{\tilde{A}} \}.
\]
The cost $|\mc{D}|$ of a decoupling scheme is measured by the number of discarded qubits, namely,
\[
|\mc{D}|:=\log |\tilde{A}|.
\]
The performance of a decoupling scheme $\mathcal{D}$ is defined as
\begin{equation}
E^{\rm{dec}}(\rho_{RA},\mathcal{D}) := \inf_{\sigma_{\bar{A}} \in \mc{S}(\bar{A})} P(\tr_{\tilde{A}}[V(\rho_{RA})V^*],\rho_R\otimes \sigma_{\bar{A}}).
\end{equation}

To further enhance the decoupling performance, Alice can introduce an auxiliary system $A'$, referred to as a catalyst, as an additional resource. In this setting, Alice prepares an auxiliary state $\sigma_{A'}\in\mathcal{S}(A')$ and applies an isometry $V:\mc{H}_A\otimes \mc{H}_{A'} \rightarrow \mc{H}_{\bar{A}}\otimes \mc{H}_{\tilde{A}}$ jointly to systems $A$ and $A'$, with the subsystem $\tilde A$ being discarded thereafter. We denote such a catalytic decoupling scheme by
\[
\mc{D}^{\rm{cat}}:=\{\sigma_{A'}, V:  \mc{H}_A \rightarrow \mc{H}_{\bar{A}} \otimes \mc{H}_{\tilde{A}} , \tr_{\tilde{A}} \}.
\]
The cost of a catalytic decoupling scheme is defined analogously as
\[
|\mc{D}^{\rm{cat}}|:=\log |\tilde{A}|.
\]
Its performance is defined as
\begin{equation}
    E^{\rm{cat}}(\rho_{RA},\mc{D}^{\rm{cat}}) := \inf_{\sigma_{\bar{A}} \in \mc{S}(\bar{A})} P(\tr_{\tilde{A}}[V(\rho_{RA}\otimes \sigma_{A'})V^*],\rho_R\otimes \sigma_{\bar{A}}).
\end{equation}

For any $r>0$, we denote by $E^{\rm dec}(\rho_{RA},r)$ and $E^{\rm cat}(\rho_{RA},r)$ the minimum achievable performances among all decoupling schemes and catalytic decoupling schemes, respectively, with cost at most $r$. More precisely,
\begin{align}
E^{\rm dec}(\rho_{RA},r)
&:=
\inf_{\mathcal{D}:|\mathcal{D}|\leq r}
E^{\rm dec}(\rho_{RA},\mathcal{D}),\\
E^{\rm cat}(\rho_{RA},r)
&:=
\inf_{\mathcal{D}^{\rm cat}:|\mathcal{D}^{\rm cat}|\leq r}
E^{\rm cat}(\rho_{RA},\mathcal{D}^{\rm cat}).
\end{align}

It is known that, when arbitrarily many copies of $\rho_{RA}$ are available, asymptotically perfect decoupling is achievable if and only if the asymptotic decoupling cost rate is at least $\frac{1}{2}I(R:A)_\rho$~\cite{Abeyesinghe_2009}. The same threshold holds in the catalytic setting~\cite{Majenz_2017,Anshu_2017}.

When the decoupling cost rate is strictly below $\frac{1}{2}I(R:A)_\rho$, the strong converse property asserts that the
performance of any sequence of decoupling schemes, including catalytic ones, converges to one, i.e., for any $r<\frac{1}{2}I(R:A)_\rho$, consider any sequence of decoupling schemes
\[
\mc{D}_n:=\{V_n:  \mc{H}_{A^n} \rightarrow \mc{H}_{\bar{A}_n} \otimes \mc{H}_{\tilde{A}_n} , \tr_{\tilde{A}_n} \}
\]
and any sequence of catalytic decoupling schemes
\[
\mc{D}_n^{\rm{cat}}:=\{\sigma_{A'_n}, V_n:  \mc{H}_{A^n}\otimes \mc{H}_{A'_n} \rightarrow \mc{H}_{\bar{A}_n} \otimes \mc{H}_{\tilde{A}_n} , \tr_{\tilde{A}_n} \},
\]
if these schemes satisfy
\[
 \limsup_{n \rightarrow \infty} \frac{1}{n}\log |\tilde{A}_n| \leq r,
\]
then
\begin{align}
\lim_{n\rightarrow\infty}
E^{\rm dec}(\rho_{RA}^{\otimes n},\mathcal{D}_n)
&=1,\\
\lim_{n\rightarrow\infty}
E^{\rm cat}(\rho_{RA}^{\otimes n},\mathcal{D}_n^{\rm cat})
&=1.
\end{align}
Moreover, the convergence is exponentially fast~\cite{li2024operationalinterpretationsandwichedrenyi,Majenz_2017,Leditzky_2016,sharma2014strongconversequantumstate}. The optimal exponential decay rates of $1-E^{\rm dec}(\rho_{RA}^{\otimes n},\mathcal{D}_n)$ and $1-E^{\rm cat}(\rho_{RA}^{\otimes n},\mathcal{D}_n^{\rm cat})$ are referred to as the strong converse exponents of quantum information decoupling and catalytic quantum information decoupling, respectively. They are formally defined as
\begin{align}
    \begin{split}
        E_{sc}^{\rm{dec}}(\rho_{RA},r):&=\inf\{ \limsup_{n \rightarrow \infty}\frac{-1}{n}\log (1-E^{\rm{dec}}(\rho^{\otimes n}_{RA},\mathcal{D}_n)) ~|~\limsup_{n \rightarrow \infty}  \frac{1}{n}\log |\tilde{A}_n|\leq r  \} \\
       &=\limsup_{n \rightarrow \infty}\frac{-1}{n}\log (1-E^{\rm{dec}}(\rho^{\otimes n}_{RA},nr) ).\\
        E_{sc}^{\rm{cat}}(\rho_{RA},r):&=\inf\{ \limsup_{n \rightarrow \infty}\frac{-1}{n}\log (1-E^{\rm{cat}}(\rho^{\otimes n}_{RA},\mathcal{D}^{\rm{cat}}_n)) ~|~\limsup_{n \rightarrow \infty}  \frac{1}{n}\log |\tilde{A}_n|\leq r  \} \\
        &=\limsup_{n \rightarrow \infty}\frac{-1}{n}\log (1-E^{\rm{cat}}(\rho^{\otimes n}_{RA},nr)).
    \end{split}
\end{align}

In this section, we establish the exact strong converse exponents of quantum information decoupling and catalytic quantum information decoupling. Interestingly, we show that allowing an auxiliary catalyst does not improve the strong converse exponent. Our main result is stated as follows.

\begin{theorem}
\label{thm:main}
    For any $\rho_{RA}\in \mc{S}(RA)$ and $r >0$, we have
    \begin{equation}
    E_{sc}^{\rm{dec}}(\rho_{RA},r)= E_{sc}^{\rm{cat}}(\rho_{RA},r)=\lim_{n \rightarrow \infty}\sup_{\alpha\in(\frac{1}{2},1)}\frac{1-\alpha}{\alpha} \{\frac{1}{n}I^{\frac{1-2\alpha}{1-\alpha},*}_{\alpha,n}(R:A)_\rho-2r  \}.
    \end{equation}
\end{theorem}

\begin{remark}
\label{rem:relation}
In~\cite{george2026renyiquantumconditionalmutual}, the authors introduced the following club-sandwiched R\'enyi mutual information for $\rho_{AC}\in \mc{S}(AC)$ and $\alpha\in (\frac{1}{2},1)$:
\begin{align}
    & \mc{I}_\alpha(A;C)_\rho= \inf_{\sigma_C \in \mc{S}(C)}\sup_{\omega_A \in \mc{S}(A):~\supp(\rho_A) \subseteq \supp(\omega_A) } \frac{1}{\alpha-1} \log Q_\alpha(\rho;\omega_A,\sigma_C),\\
    &Q_\alpha(\rho;\omega_A,\sigma_C):=\tr \left[ \left(\rho_{AC}^{\frac{1}{2}}(\rho_{A}^{\frac{1}{2}}\omega_{A}^{\frac{1-2\alpha}{\alpha}}\rho_{A}^{\frac{1}{2}}\otimes \sigma_C^{\frac{1-\alpha}{\alpha}}) \rho_{AC}^{\frac{1}{2}}  \right)^\alpha\right].
\end{align}
Interestingly, this quantity provides a single-letter characterization of the regularized R\'enyi  information quantity appearing in~Theorem~\ref{thm:main}. We establish this connection below.

For any $\rho_{RA}\in \mc{S}(RA)$ and $n\in \mathbb{N}$, we first show

\begin{equation}
\label{equ:rem1}
    \begin{split}
   & \sup_{\sigma_{A^n} \in \mc{S}(A^n)} \inf_{\omega_{R^n} \in \mc{S}(R^n):~\supp(\rho_R^{\otimes n}) \subseteq \supp(\omega_{R^n})} Q_\alpha (\rho^{\otimes n};\omega_{R^n},\sigma_{A^n})\\
   \leq &  \sup_{\sigma_{A^n}\in \mc{S}(A^n)}Q_\alpha (\rho^{\otimes n};\omega^u_{R^n},\sigma_{A^n}) \\
   =&\sup_{\sigma_{A^n}\in \mc{S}_{\rm{sym}}(A^n)}
        Q_{\alpha}(\rho^{\otimes n};\omega^u_{R^n},\sigma_{A^n})\\
    \leq& v_{n,|A|}^{1-\alpha} Q_{\alpha}(\rho^{\otimes n};\omega^u_{R^n},\sigma^u_{A^n})\\
    = & v_{n,|A|}^{1-\alpha} Q_{\alpha,n}^{\frac{1-2\alpha}{1-\alpha},*}(\rho_{RA}),
    \end{split}
\end{equation}
where the first equality follows from the concavity of $Q_\alpha (\rho^{\otimes n};\omega^u_{R^n},\cdot) 
   $~\cite[Lemma B.1]{rubboli2026quantumconditionalentropiesconvex} and the permutation invariance of $\rho_{RA}^{\otimes n}$ and $\omega_{R^n}^u$, the last inequality is due to Lemma~\ref{lem:sym} and the operator monotonicity of the function $x\mapsto x^\alpha$ for $0<\alpha<1$.

Similarly, we have 

\begin{equation}
\label{equ:rem2}
    \begin{split}
        &\sup_{\sigma_{A^n} \in \mc{S}(A^n)} \inf_{\omega_{R^n} \in \mc{S}(R^n):~\supp(\rho_R^{\otimes n}) \subseteq \supp(\omega_{R^n})} Q_\alpha (\rho^{\otimes n};\omega_{R^n},\sigma_{A^n})\\
        \geq & \inf_{\omega_{R^n} \in \mc{S}(R^n):~\supp(\rho_R^{\otimes n}) \subseteq \supp(\omega_{R^n})} Q_\alpha (\rho^{\otimes n};\omega_{R^n},\sigma^u_{A^n}) \\
        =&\inf_{\omega_{R^n} \in \mc{S}_{\rm{sym}}(R^n) :~\supp(\rho_R^{\otimes n}) \subseteq \supp(\omega_{R^n})} Q_\alpha (\rho^{\otimes n};\omega_{R^n},\sigma^u_{A^n}) \\
        \geq & v_{n,|R|}^{1-2\alpha} Q_\alpha (\rho^{\otimes n};\omega^u_{R^n},\sigma^u_{A^n}) \\
        =& v_{n,|R|}^{1-2\alpha} Q_{\alpha,n}^{\frac{1-2\alpha}{1-\alpha},*}(\rho_{RA}),
    \end{split}
\end{equation}
in this case, the equality follows from the convexity of $Q_\alpha (\rho^{\otimes n};\cdot,\sigma^u_{A^n}) $ and the permutation invariance of $\rho_{RA}^{\otimes n}$ and $\sigma_{A^n}^u$, the last inequality is again from   Lemma~\ref{lem:sym} and the operator monotonicity of the function $x\mapsto x^\alpha$ for $0<\alpha<1$.

Eq.~(\ref{equ:rem1}) and Eq.~(\ref{equ:rem2}) together imply that 
\begin{equation}
    \begin{split}
        \mc{I}_\alpha(R;A)_\rho =\frac{1}{n} \mc{I}_\alpha(R^n;A^n)_{\rho^{\otimes n}} \geq \frac{1}{n} I^{\frac{1-2\alpha}{1-\alpha},*}_{\alpha,n}(R:A)_\rho-\frac{1}{n}\log v_{n,|A|}
    \end{split}
\end{equation}
and 
\begin{equation}
    \begin{split}
        \mc{I}_\alpha(R;A)_\rho =\frac{1}{n} \mc{I}_\alpha(R^n;A^n)_{\rho^{\otimes n}} \leq \frac{1}{n} I^{\frac{1-2\alpha}{1-\alpha},*}_{\alpha,n}(R:A)_\rho+\frac{2\alpha-1}{n(1-\alpha)}\log v_{n,|R|},
    \end{split}
\end{equation}
where the equality comes form the additivity of the club-sandwiched R\'enyi mutual information~\cite[Theorem~1.1~(iii)]{george2026renyiquantumconditionalmutual}.

As a result, we have
\begin{equation}
    \begin{split}
    &\sup_{\alpha\in(\frac{1}{2},1)}\frac{1-\alpha}{\alpha} \{ \mc{I}_\alpha(R;A)_\rho-2r \}\\
    \geq & \lim_{n \rightarrow \infty}\left[\sup_{\alpha\in(\frac{1}{2},1)}\frac{1-\alpha}{\alpha} \{ \mc{I}_\alpha(R;A)_\rho-2r \} + \frac{1}{n}\log v_{n,|A|} \right]\\
    \geq &\lim_{n \rightarrow \infty} \sup_{\alpha\in(\frac{1}{2},1)}\frac{1-\alpha}{\alpha} \{ \mc{I}_\alpha(R;A)-2r+ \frac{1}{n}\log v_{n,|A|} \}  \\
    \geq &\lim_{n \rightarrow \infty} \sup_{\alpha\in(\frac{1}{2},1)}\frac{1-\alpha}{\alpha} \{\frac{1}{n}I^{\frac{1-2\alpha}{1-\alpha},*}_{\alpha,n}(R:A)_\rho-2r  \}  \\
      \geq  &\lim_{n \rightarrow \infty}\sup_{\alpha\in(\frac{1}{2},1)}\frac{1-\alpha}{\alpha} \{ \mc{I}_\alpha(R;A)_\rho-2r- \frac{2\alpha-1}{n(1-\alpha)}\log v_{n,|R|} \} \\
      \geq & \lim_{n \rightarrow \infty} \left[\sup_{\alpha\in(\frac{1}{2},1)}\frac{1-\alpha}{\alpha} \{ \mc{I}_\alpha(R;A)_\rho-2r \}-\frac{1}{n}\log v_{n,|R|} \right] \\
      =&\sup_{\alpha\in(\frac{1}{2},1)}\frac{1-\alpha}{\alpha} \{ \mc{I}_\alpha(R;A)_\rho-2r \}.
    \end{split}
\end{equation}
\end{remark}

\subsection{Achievability part}

In this subsection, we establish the achievability part of Theorem~\ref{thm:main}. To this end, we first introduce an auxiliary quantity $L(\rho_{RA},r)$, defined in terms of the club Log-Euclidean R\'enyi mutual information, as
\begin{equation}
  L(\rho_{RA},r):=\sup_{\alpha\in(\frac{1}{2},1)} \frac{1-\alpha}{\alpha}\left\{ I_\alpha^{\frac{1-2\alpha}{1-\alpha},\flat} (R:A)_\rho-2r\right\}.
\end{equation}
We then derive a variational characterization of $L(\rho_{RA},r)$, which will serve as a key ingredient in the proof.

\begin{proposition}
\label{pro:var}
    For any $\rho_{RA} \in \mc{S}(RA)$ and $r>0$, we have
    \begin{equation}
     L(\rho_{RA},r)=\inf_{\tau_{RA} \in \mc{S}(RA)} \{  D(\tau_{RA}\|\rho_{RA})+D(\tau_R\|\rho_R)+|I(R:A)_\tau-2r|^+ \}.
    \end{equation}
\end{proposition}

\begin{proof}
It follows from Proposition~\ref{prop:varlog} that
\begin{equation}
\begin{split}
   & \sup_{\alpha \in (\frac{1}{2},1)} \frac{1-\alpha}{\alpha} \{ I_\alpha^{\frac{1-2\alpha}{1-\alpha},\flat}(R:A)_\rho -2r \}\\
   =&\sup_{\alpha \in (\frac{1}{2},1)}\inf_{\tau_{RA}\in\mc{S}(RA)} \frac{1-\alpha}{\alpha} \{\frac{\alpha}{1-\alpha}D(\tau_{RA}\|\rho_{RA})+\frac{\alpha}{1-\alpha}D(\tau_R\|\rho_R)+I(R:A)_\tau-2r       \}\\
   =&\sup_{s \in (0,1)}\inf_{\tau_{RA}\in\mc{S}(RA)} \{D(\tau_{RA}\|\rho_{RA})+D(\tau_R\|\rho_R)+s(I(R:A)_\tau-2r)   \\
   =&\inf_{\tau_{RA}\in\mc{S}(RA)} \{  D(\tau_{RA}\|\rho_{RA})+D(\tau_R\|\rho_R)+|I(R:A)_\tau-2r|^+ \},
\end{split}
\end{equation}
where the third line is due to Sion's minimax theorem.
\end{proof}

In the following, we show that $L(\rho_{RA},r)$ provides an upper bound on the strong converse exponents of both quantum information decoupling and catalytic quantum information decoupling.

\begin{lemma}
\label{lem:upper}
    Let $\rho_{RA} \in \mc{S}(RA)$ and $r>0$. Then
    \begin{equation}
 E_{sc}^{\rm{cat}}(\rho_{RA},r)\leq E_{sc}^{\rm{dec}}(\rho_{RA},r) \leq L(\rho_{RA},r).
    \end{equation}
\end{lemma}
\begin{proof}
The first inequality follows directly from the definitions of the two strong converse exponents, since catalytic decoupling includes ordinary decoupling as a special case. It therefore suffices to establish the second inequality.

To this end, fix an arbitrary state $\tau_{RA}\in\mathcal S(RA)$ and consider the variational expression for $L(\rho_{RA},r)$. We distinguish two cases according to whether $I(R:A)_\tau$ is smaller than $2r$.

\noindent \textbf{Case 1:} $I(R:A)_\tau<2r$.

Since $r>\frac{1}{2}I(R:A)_\rho$, the asymptotic achievability result for quantum information decoupling~\cite{Abeyesinghe_2009} implies that there exists a sequence of decoupling schemes
 $$\left\{\mc{D}_n=\{V_n:\mc{H}_{A^n} \rightarrow\mc{H}_{\bar{A}_n}\mc{H}_{\tilde{A}_n}, \tr_{\tilde{A}_n}\}\right\}_{n \in \mathbb{N}}$$ 
 such that
\begin{align}
    \begin{split}
       & \lim_{n \rightarrow \infty} \|\tr_{\tilde{A}_n}[V_n(\tau_{RA}^{\otimes n})V_n^*]-\tau^{\otimes n}_{R}\otimes \omega_{\bar{A}_n}\|_1=0,\\
      &  \lim_{n \rightarrow \infty} \frac{1}{n}\log |\tilde{A}_n| \leq r,
    \end{split}
\end{align}
where $\omega_{\bar{A}_n}$ denotes the marginal state on $\bar{A}_n$ of $\tr_{\tilde{A}_n}[V_n(\tau_{RA}^{\otimes n})V_n^*]$. 

Moreover, the relative-entropy estimate in \cite[Lemma~26]{li2024operationalinterpretationsandwichedrenyi} gives
\begin{equation}
\label{equ:ke}
    \lim_{n \rightarrow \infty} \frac{1}{n} D(\tr_{\tilde{A}_n}[V_n(\tau_{RA}^{\otimes n})V_n^*]\|\tau^{\otimes n}_{R}\otimes \omega_{\bar{A}_n})=0.
\end{equation}
We now apply the same sequence of decoupling schemes to $\{\rho_{RA}^{\otimes n} \}_{n \in \mathbb{N}}$ and the corresponding decoupling performances can be evaluated as 
\begin{equation}
\label{equ:f1eva}
    \begin{split}
        &-\log \max_{\sigma_{\bar{A}_n} \in \mc{S}(\bar{A}_n)}F^2(\tr_{\tilde{A}_n}[V_n(\rho_{RA}^{\otimes n})V_n^*], \rho_{R}^{\otimes n}\otimes \sigma_{\bar{A}_n}) \\
        \leq &-\log F^2(\tr_{\tilde{A}_n}[V_n(\rho_{RA}^{\otimes n})V_n^*], \rho_{R}^{\otimes n}\otimes \omega_{\bar{A}_n}) \\
        \leq &D(\tr_{\tilde{A}_n}[V_n(\tau_{RA}^{\otimes n})V_n^*]\|\tr_{\tilde{A}_n}[V_n(\rho_{RA}^{\otimes n})V_n^*])+D(\tr_{\tilde{A}_n}[V_n(\tau_{RA}^{\otimes n})V_n^*]\|\rho_R^{\otimes n}\otimes \omega_{\bar{A}_n}) \\
        =&D(\tr_{\tilde{A}_n}[V_n(\tau_{RA}^{\otimes n})V_n^*]\|\tr_{\tilde{A}_n}[V_n(\rho_{RA}^{\otimes n})V_n^*])+nD(\tau_R\|\rho_R)+D(\tr_{\tilde{A}_n}[V_n(\tau_{RA}^{\otimes n})V_n^*]\|\tau_R^{\otimes n}\otimes \omega_{\bar{A}_n}) \\
        \leq&nD(\tau_{RA}\|\rho_{RA})+nD(\tau_R\|\rho_R)+D(\tr_{\tilde{A}_n}[V_n(\tau_{RA}^{\otimes n})V_n^*]\|\tau_R^{\otimes n}\otimes \omega_{\bar{A}_n}),
    \end{split}
\end{equation}
where the third line is from Lemma~\ref{lem:fidelity-re}, and the last line is due to the data processing inequality. Combining Eq.~(\ref{equ:ke}) and Eq.~(\ref{equ:f1eva}), and using the definition of the strong converse exponent, we conclude that
\begin{equation}
     E_{sc}^{\rm{dec}}(\rho_{RA},r) \leq D(\tau_{RA}\|\rho_{RA})+D(\tau_{R}\|\rho_R)=D(\tau_{RA}\|\rho_{RA})+D(\tau_{R}\|\rho_R)+|I(R:A)_\tau-2r|^+,
\end{equation}
where the last equality follows from $I(R:A)_\tau< 2r$.

\noindent \textbf{Case 2:} $I(R:A)_\tau\geq 2r$.

 Fix an arbitrary $\delta>0$, and set $$r_1=\frac{1}{2}I(R:A)_\tau+\delta.$$
Since $r_1>\frac{1}{2}I(R:A)_\tau$, the arguments in \textbf{Case 1}, with $r_1$ in place of $r$, yields a sequence of decoupling schemes $\left\{\mc{D}_n=\{V_n:\mc{H}_{A^n} \rightarrow\mc{H}_{\bar{A}_n}\mc{H}_{\tilde{A}_n}, \tr_{\tilde{A}_n}\}\right\}_{n \in \mathbb{N}}$ and a sequence of quantum states $\{\omega_{\bar{A}_n}\}_{n \in \mathbb{N}}$ such that
\begin{align}
&\lim_{n \rightarrow \infty}-\frac{1}{n}\log  F^2(\tr_{\tilde{A}_n}[V_n(\rho_{RA}^{\otimes n})V_n^*], \rho_{R}^{\otimes n}\otimes \omega_{\bar{A}_n}) \leq  D(\tau_{RA}\|\rho_{RA})+D(\tau_R\|\rho_R) , \label{equ:fromf1}\\
&\lim_{n \rightarrow \infty} \frac{1}{n}\log |\tilde{A}_n| = r_1. \label{equ:fromf12}
\end{align}
By Uhlmann's theorem, for each $n$, there exists an extension $\omega_{\bar{A}_n\tilde{A}_nR^n}$ of $\rho_{R}^{\otimes n}\otimes \omega_{\bar{A}_n}$ such that
\begin{equation}
    F^2(\tr_{\tilde{A}_n}[V_n(\rho_{RA}^{\otimes n})V_n^*], \rho_{R}^{\otimes n}\otimes \omega_{\bar{A}_n}) =F^2(V_n(\rho_{RA}^{\otimes n})V_n^*,  \omega_{\bar{A}_n\tilde{A}_nR^n}).
\end{equation}
We next split the discarded system as
$$\mc{H}_{\tilde{A}_n}=\mc{H}_{\bar{A}’_n}\otimes \mc{H}_{\tilde{A}'_n},$$
where the dimensions are chosen such that
\begin{equation}
\label{equ:f2}
    \limsup_{n \rightarrow \infty} \frac{1}{n} \log |\tilde{A}'_n| \leq r,~\limsup_{n \rightarrow \infty} \frac{1}{n} \log |\bar{A}'_n| \leq r_1-r.
\end{equation}
We now construct a new sequence of decoupling schemes by retaining $\bar{A}'_n$ as part of the output system and discarding only $\tilde{A}'_n$. In other words, the new schemes are given by
\[
\left\{\mc{D}'_n=\{V_n:\mc{H}_{A^n} \rightarrow\mc{H}_{\bar{A}_n}\mc{H}_{\tilde{A}_n}, \tr_{\tilde{A}'_n}\}\right\}_{n \in \mathbb{N}}.
\]
Their decoupling costs satisfy the required asymptotic rate constraint by Eq.~(\ref{equ:f2}) and 
their performances can be evaluated as
\begin{equation}
\label{equ:f2final}
\begin{split}
   F^2(\tr_{\tilde{A}_n}[V_n(\rho_{RA}^{\otimes n})V_n^*], \rho_{R}^{\otimes n}\otimes \omega_{\bar{A}_n}) &=F^2(V_n(\rho_{RA}^{\otimes n})V_n^*,  \omega_{\bar{A}_n\tilde{A}_nR^n}) \\
   &\leq F^2(\tr_{\tilde{A}'}[V_n(\rho_{RA}^{\otimes n})V_n^*],  \omega_{\bar{A}'_n\tilde{A}_nR^n})\\
   &\leq F^2(\tr_{\tilde{A}'}[V_n(\rho_{RA}^{\otimes n})V_n^*], |\bar{A}'_n|\rho_{R}^{\otimes n}\otimes \omega_{\tilde{A}_n}\otimes I_{\bar{A}'}) \\
   &\leq \max_{\sigma_{\bar{A}_n\bar{A}'_n} \in \mc{S}(\bar{A}_n\bar{A}'_n)}|\bar{A}'_n|^2F^2(\tr_{\tilde{A}'}[V_n(\rho_{RA}^{\otimes n})V_n^*], \rho_{R}^{\otimes n}\otimes \sigma_{\bar{A}_n\bar{A}'_n}),
\end{split}
\end{equation}
where the second line comes from the monotonicity of fidelity under quantum channels, and the third line is from Lemma~\ref{lem:opein} in Appendix.

Eq.~(\ref{equ:fromf1}), Eq.~(\ref{equ:fromf12}), Eq.~(\ref{equ:f2}) and Eq.~(\ref{equ:f2final}) give
\begin{equation}
\label{equ:fif2}
    \begin{split}
       & E_{sc}^{\rm{dec}}(\rho_{RA},r)\\
       \leq & \lim_{n\rightarrow \infty}\frac{-1}{n} \log \max_{\sigma_{\bar{A}_n\bar{A}'_n} \in \mc{S}(\bar{A}_n\bar{A}'_n)}F^2(\tr_{\tilde{A}'}[V_n(\rho_{RA}^{\otimes n})V_n^*], \rho_{R}^{\otimes n}\otimes \sigma_{\bar{A}_n\bar{A}'_n}) \\
       \leq& D(\tau_{RA}\|\rho_{RA})+D(\tau_R\|\rho_R)+I(R:A)_\tau-2r+2\delta.
    \end{split}
\end{equation}
Since $\delta>0$ is arbitrary, letting $\delta \rightarrow 0$ gives
\begin{equation}
\begin{split}
    E_{sc}^{\rm{dec}}(\rho_{RA},r)&\leq  D(\tau_{RA}\|\rho_{RA})+D(\tau_{R}\|\rho_R)+I(R:A)_\tau-2r \\
    &=D(\tau_{RA}\|\rho_{RA})+D(\tau_{R}\|\rho_R)+|I(R:A)_\tau-2r|^+,
\end{split}
\end{equation}
where the last equality follows from $I(R:A)_\tau \geq 2r$.

Combining the two cases, we conclude that, for every $\tau_{RA} \in \mc{S}(RA)$,
\begin{equation}
    E_{sc}^{\rm{dec}}(\rho_{RA},r)\leq  D(\tau_{RA}\|\rho_{RA})+D(\tau_{R}\|\rho_R)+|I(R:A)_\tau-2r|^+.
\end{equation}
Taking the infimum over $\tau_{RA}\in\mathcal S(RA)$ and invoking the variational characterization of $L(\rho_{RA},r)$, we obtain
\begin{equation}
   E_{sc}^{\rm{dec}}(\rho_{RA},r) \leq L(\rho_{RA},r). 
\end{equation}

\end{proof}

In the final step, we employ the pinching technique to refine the upper bound in Lemma~\ref{lem:upper} and establish the desired expression in terms of the club-sandwiched Rényi mutual information. This completes the proof of the achievability part of Theorem~\ref{thm:main}.

\begin{proofof}[of the achievability part of Theorem~\ref{thm:main}]
Fix $\delta>0$. Since 
\[
\lim_{m \rightarrow \infty} \frac{1}{m}\log v_{m,|A|} =0,
\]
there exists a sufficiently large integer $N_\delta$ such that 
\[
\frac{1}{m}\log v_{m,|A|} \leq \delta
\]
for all $m \geq N_\delta$. Fix such an integer $m$ and define
\[\tilde{\rho}_{R^mA^m}=\mc{E}_{\sigma_{R^n}^u}\circ\mc{E}_{\rho_{R}^{\otimes m}} \otimes \mc{E}_{\sigma_{A^n}^u}(\rho_{RA}^{\otimes m}).
\]
It follows from Lemma Lemma~\ref{lem:upper} that, there exists a sequence of decoupling schemes $\big\{\{U_k: A^{mk} \rightarrow \bar{A}_{m,k}\tilde{A}_{m,k}, \tr_{\tilde{A}_{m,k}}\}\big \}_{k \in \mathbb{N}}$ and a sequence of states $\{\omega_{\bar{A}_{m,k}}\}_{k \in \mathbb{N}}$ such that
    \begin{align}
           &\lim_{k\rightarrow \infty} \frac{-1}{k} F^2(\tr_{\tilde{A}_{m,k}}[U_k(\tilde{\rho}^{\otimes k}_{R^mA^m})U_k^*],\rho_R^{\otimes mk}\otimes \omega_{\bar{A}_{m,k}}) \leq \sup_{\alpha\in(\frac{1}{2},1)}
           \frac{1-\alpha}{\alpha} \big\{I_\alpha^{\flat,\frac{1-2\alpha}{1-\alpha}} (R^m:A^m)_{\tilde{\rho}}-2m(r-\delta)  \big\} \label{equ:f3}, \\
           &\lim_{k \rightarrow \infty} \frac{1}{k} \log |\tilde{A}_{m,k}| \leq m(r-\delta).
    \end{align}
By the Stinespring dilation theorem, there exist an auxiliary system $\hat{A}$ with $|\hat{A}|\leq v_{m,|A|}$ and an isometry
$V:\mc{H}_{A^m} \rightarrow \mc{H}_{A^m}\otimes \mc{H}_{\hat{A}}$ such that
\begin{equation}
    \mc{E}_{\sigma_{A^m}^u}(\cdot)=\tr_{\hat{A}} V(\cdot)V^*.
\end{equation}
For an arbitrary integer $n$, write $n=mk+l$, where $0\leq l\leq m-1$. We construct a decoupling scheme for $\rho_{RA}^{\otimes n}$ by applying $V^{\otimes k}$ to the first $mk$ copies of $A$, followed by $U_k$, while leaving the remaining $l$ copies unchanged. More precisely, the isometry is
\[
U_k V^{\otimes k}\otimes I_{A^l},
\]
and we discard the systems $\tilde{A}_{m,k}\hat{A}^kA^l$. The resulting state on $R^n\bar{A}_{m,k}$ is 
\begin{equation}
    \tr_{\tilde{A}_{m,k}}[U_k(\mc{E}_{\sigma_{A^m}^u}^{\otimes k}(\rho_{RA}^{\otimes mk}))U_k^*]\otimes \rho_R^{\otimes l}.
\end{equation}
The decoupling cost of this scheme satisfies
\begin{equation}
\label{equ:ratsat}
    \lim_{n \rightarrow \infty}\frac{1}{n} \log |\tilde{A}_{m,k}||\hat{A}|^k|A|^l \leq r-\delta+\frac{\log v_{m,|A|}}{m} \leq r
\end{equation}
and the performance of it can be estimated as 
\begin{equation}
\label{equ:las}
\begin{split}
&\max_{\sigma_{\bar{A}_{m,k}} \in \mc{S}(\bar{A}_{m,k})} F^2(\tr_{\tilde{A}_{m,k}}[U_k(\mc{E}_{\sigma_{A^m}^u}^{\otimes k}(\rho_{RA}^{\otimes mk}))U_k^*]\otimes \rho_R^{\otimes l}, \rho_R^{\otimes mk+l} \otimes \sigma_{\bar{A}_{m,k}}) \\
&\geq F^2(\tr_{\tilde{A}_{m,k}}[U_k(\mc{E}_{\sigma_{A^m}^u}^{\otimes k}(\rho_{RA}^{\otimes mk}))U_k^*], \rho_R^{\otimes mk} \otimes \omega_{\bar{A}_{m,k}}) \\
&\geq \frac{1}{v^k_{m,|R|}v^k(\rho_R^{\otimes m})} F^2(\tr_{\tilde{A}_{m,k}}[U_k(\tilde{\rho}^{\otimes k}_{R^mA^m})U_k^*],\rho_R^{\otimes mk}\otimes \omega_{\bar{A}_{m,k}}) ,
\end{split}
\end{equation}
where the last inequality is from Lemma~\ref{lem:appen1} in Appendix. Eq.~(\ref{equ:f3}), Eq.~(\ref{equ:ratsat}) and Eq.~(\ref{equ:las}) give
\begin{equation}
\begin{split}
&E_{sc}^{\rm{dec}}(\rho_{RA},r)\\
   \leq& \lim_{n \rightarrow \infty} \frac{-1}{n} \log \max_{\sigma_{\bar{A}_{m,k}}\in \mc{S}(\bar{A}_{m,k})} F^2(\tr_{\tilde{A}_{m,k}}[U_k(\mc{E}_{\sigma_{A^m}^u}^{\otimes k}(\rho_{RA}^{\otimes mk}))U_k^*]\otimes \rho_R^{\otimes l}, \rho_R^{\otimes mk+l} \otimes \sigma_{\bar{A}_{m,k}}) \\
    \leq &\sup_{\alpha\in(\frac{1}{2},1)}
           \frac{1-\alpha}{\alpha} \big\{\frac{1}{m}I_\alpha^{\flat,\frac{1-2\alpha}{1-\alpha}} (R^m:A^m)_{\tilde{\rho}}-2r   \big\}+\frac{1}{m}\log v_{m,|R|}+\frac{1}{m}\log v(\rho_R^{\otimes m})+2\delta.
           \end{split}
\end{equation}
It remains to convert the club Log-Euclidean R\'enyi mutual information in (5) into the desired club-sandwiched quantity. Applying Lemma~\ref{lem:compr} in Appendix, we obtain
\begin{equation}
\label{equ:pinlast}
    \begin{split}
     & E_{sc}^{\rm{dec}}(\rho_{RA},r) \\
    \leq &   \sup_{\alpha\in (\frac{1}{2},1)}\frac{1-\alpha}{\alpha} \left\{ \frac{1}{m}\frac{1}{\alpha-1} \log \Pi_{\tilde{\rho}_{R^mA^m}}e^{H(\tilde{\rho}_{R^mA^m},\alpha) }-2r    \right \} \\
   & +\frac{2}{m}\log v_{m,|R|}+\frac{1}{m}\log v(\rho_R^{\otimes m})+\frac{1}{m}\log v_{m,|A|}+2\delta \\
    =&\sup_{\alpha\in (\frac{1}{2},1)}\frac{1-\alpha}{\alpha} \{ \frac{1}{m}\frac{1}{\alpha-1} \log \tr(\big(\sigma_{R^m}^u\otimes\sigma^u_{A^m})^{\frac{1-2\alpha}{2\alpha}}(\rho_{R}^{\otimes n}\otimes \sigma_{A^m}^u)^{\frac{1}{2}}\tilde{\rho}_{R^mA^m}(\rho_{R}^{\otimes n}\otimes \sigma_{A^m}^u)^{\frac{1}{2}}\\&(\sigma_{R^m}^u\otimes\sigma^u_{A^m})^{\frac{1-2\alpha}{2\alpha}}\big)^\alpha-2r   \}
    +\frac{2}{m}\log v_{m,|R|}+\frac{1}{m}\log v(\rho_R^{\otimes m})+\frac{1}{m}\log v_{m,|A|} +2\delta\\
    \leq & \sup_{\alpha\in (\frac{1}{2},1)}\frac{1-\alpha}{\alpha} \{ \frac{1}{m}\frac{1}{\alpha-1} \log \tr(\big(\sigma_{R^m}^u\otimes\sigma^u_{A^m})^{\frac{1-2\alpha}{2\alpha}}(\rho_{R}^{\otimes n}\otimes \sigma_{A^m}^u)^{\frac{1}{2}}\rho^{\otimes m}_{RA}(\rho_{R}^{\otimes n}\otimes \sigma_{A^m}^u)^{\frac{1}{2}}(\sigma_{R^m}^u\otimes\sigma^u_{A^m})^{\frac{1-2\alpha}{2\alpha}}\big)^\alpha\\
    &+\frac{1}{m}\frac{\alpha}{1-\alpha}\log v_{m,|R|}v(\rho_{R}^{\otimes m})v_{m,|A|}-2r     \}+\frac{2}{m}\log v_{m,|R|}+\frac{1}{m}\log v(\rho_R^{\otimes m})+\frac{1}{m}\log v_{m,|A|}+2\delta \\
    =&\sup_{\alpha\in (\frac{1}{2},1)}\frac{1-\alpha}{\alpha} \{ \frac{1}{m}\frac{1}{\alpha-1} \log \tr(\big(\sigma_{R^m}^u\otimes\sigma^u_{A^m})^{\frac{1-2\alpha}{2\alpha}}(\rho_{R}^{\otimes n}\otimes \sigma_{A^m}^u)^{\frac{1}{2}}\rho^{\otimes m}_{RA}(\rho_{R}^{\otimes n}\otimes \sigma_{A^m}^u)^{\frac{1}{2}}\\&(\sigma_{R^m}^u\otimes\sigma^u_{A^m})^{\frac{1-2\alpha}{2\alpha}}\big)^\alpha-2r     \}
    +\frac{3}{m}\log v_{m,|R|}+\frac{2}{m}\log v(\rho_R^{\otimes m})+\frac{2}{m}\log v_{m,|A|}+2\delta,
    \end{split}
\end{equation}
where the first equality is because that $\tilde{\rho}_{R^mA^m}$, $\sigma_{R^m}^u\otimes \sigma_{A^m}^u$ and $\rho_{R}^{\otimes m}\otimes \sigma_{A^m}^u$ commute pairwise, the second inequality comes from the pinching inequality and the operator monotonicity of the function $x\mapsto x^\alpha$ for $0<\alpha<1$. 

Since Eq.~(\ref{equ:pinlast}) holds for every sufficiently large $m$ and $\delta>0$, by letting $m \rightarrow \infty$ and $\delta \rightarrow 0$, we complete the proof.
\end{proofof}

\subsection{Optimality part}
\label{subsec:opt}

In this section, we establish the optimality part of Theorem~\ref{thm:main}, thereby completing its proof. The key ingredient is a tight connection between the partially smoothed mutual max-information~\cite{Anshu_2020} and quantum information decoupling.

Recall that, for any $\rho_{RA}\in \mc{S}(RA)$ and $0 \leq \epsilon \leq 1$, the partially smoothed mutual max-information is defined as
\begin{equation}
   I^\epsilon_{\rm max}(\dot{R}:A)_\rho
:=\inf_{\substack{
 \tilde\rho_{RA}\in\mc{S}(AR):\\
 P(\tilde\rho_{AR},\rho_{AR})\leq\epsilon,\;
 \tilde{\rho}_{R}=\rho_{R} }}
\inf_{\sigma_A \in \mc{S}(A)}D_{\rm max}
\left(
 \tilde\rho_{AR}
 \middle\|
 \rho_{R} \ox \sigma_{A} 
\right).
\end{equation}
We further define the minimum decoupling costs required to achieve a performance of at most $\epsilon$ as
\begin{align}
    &C^{\rm{dec}}(\rho_{RA},\epsilon):=\inf\{ |\mc{D}|~|~E^{\rm{dec}}(\rho_{RA},\mc{D}) \leq \epsilon\}, \\
    &C^{\rm{cat}}(\rho_{RA},\epsilon):= \inf\{ |\mc{D}^{\rm{cat}}|~|~E^{\rm{cat}}(\rho_{RA},\mc{D}^{\rm{cat}}) \leq \epsilon\}.
\end{align}
The following result provides a tight characterization of these minimum costs in terms of the partially smoothed mutual max-information.
\begin{lemma}
\label{lem:relpar}
For any $\rho_{RA} \in \mc{S}(RA)$ and $0\leq \epsilon \leq 1$, we have
\begin{equation}
    I^\epsilon_{\rm max}(\dot{R}:A)_\rho \leq 2C^{\rm{cat}}(\rho_{RA},\epsilon) \leq 2C^{\rm{dec}}(\rho_{RA},\epsilon).
 \end{equation}
\end{lemma}
\begin{proof}
The second inequality follows directly from the fact that ordinary decoupling schemes are a special case of catalytic decoupling schemes. It therefore suffices to establish the first inequality.

Consider an arbitrary catalytic decoupling scheme $$\mc{D}^{\rm{cat}}=\{\sigma_{A'}, V_{AA'\rightarrow \tilde{A}\bar{A}} , \tr_{\tilde{A}}     \}$$ 
satisfying $$E^{\rm{cat}}(\rho_{RA},\mc{D}^{\rm{cat}}) \leq \epsilon.$$ 
By the data processing inequality of the partially smoothed mutual max-information, we obtain
\begin{equation}
\begin{split}
    &I^\epsilon_{\rm max}(\dot{R}:A)_\rho \\
    =&I^\epsilon_{\rm max}(\dot{R}:AA')_{\rho \ox\sigma} \\
    =&I^\epsilon_{\rm max}(\dot{R}:\tilde{A}\bar{A})_{V(\rho \ox\sigma)V^*} \\
    \leq & 2\log|\tilde{A}|+I^\epsilon_{\rm max}(\dot{R}:\tilde{A}\bar{A})_{\tr_{\tilde{A}}[V(\rho \ox\sigma)V^*]} \\
    =&2\log|\tilde{A}|,
\end{split}
\end{equation}
where the inequality is due to Lemma~\ref{lem:monohash} in Appendix.
\end{proof}

By taking the inverse relations of the quantities in Lemma~\ref{lem:relpar}, we obtain the following comparison of the corresponding optimal decoupling performances.
 \begin{lemma}
 \label{lem:revrel}
     For any $\rho_{RA}\in \mc{S}(RA)$ and $r>0$, we have
     \begin{equation}
     \begin{split}
& \inf\{ P(\tilde{\rho}_{RA}, \rho_{RA})~|~\tilde{\rho}_{RA} \in \mc{S}(RA), (\exists \sigma_A \in \mc{S}(A)),\tilde{\rho}_{RA}\leq 2^r \rho_R \otimes \sigma_A, \tilde{\rho}_{R}=\rho_R   \}     \\
 \leq &E^{\rm{cat}}(\rho_{RA},\frac{1}{2}r)\\
 \leq &E^{\rm{dec}}(\rho_{RA},\frac{1}{2}r).
 \end{split}
\end{equation}
 \end{lemma}
 
\begin{proof}
By the definition of the partially smoothed mutual max-information, we have
\begin{equation}
\begin{split}
& \inf\{ P(\tilde{\rho}_{RA}, \rho_{RA})~|~\tilde{\rho}_{RA} \in \mc{S}(RA), (\exists \sigma_A \in \mc{S}(A)),\tilde{\rho}_{RA}\leq 2^r \rho_R \otimes \sigma_A, \tilde{\rho}_{R}=\rho_R   \}  \\
=&\inf\{ \epsilon~|~I_{\rm{max}}^{\epsilon, \Delta}(\dot{R}:A)_\rho \leq r\}.
        \end{split}
    \end{equation}
Furthermore, Lemma~\ref{lem:relpar} implies that
\[
I^\epsilon_{\rm max}(\dot{R}:A)_\rho \leq 2C^{\rm{cat}}(\rho_{RA},\epsilon) \leq 2C^{\rm{dec}}(\rho_{RA},\epsilon).
\]
Consequently, 
    \begin{equation}
        \begin{split}
&\inf\{ \epsilon~|~I_{\rm{max}}^{\epsilon, \Delta}(\dot{R}:A)_\rho \leq r\} \\
\leq&\inf\{\epsilon~|~2C^{\rm{cat}}(\rho_{RA},\epsilon) \leq r\} \\
=&E^{\rm{cat}}(\rho_{RA},\frac{1}{2}r) \\
\leq&\inf\{\epsilon~|~2C^{\rm{dec}}(\rho_{RA},\epsilon) \leq r\} \\
=&E^{\rm{dec}}(\rho_{RA},\frac{1}{2}r),
        \end{split}
    \end{equation}
where the equalities follow from the definitions of the corresponding optimal decoupling performances. This completes the proof. \(\square\)    
\end{proof}

We are now ready to establish the optimality part of Theorem~\ref{thm:main}.

\begin{proof}
By Lemma~\ref{lem:revrel}, for every $n \in \mathbb{N}$, we have
\begin{equation}
\label{equ:syfi}
     \begin{split}
& \inf\{ P(\tilde{\rho}_{R^nA^n}, \rho^{\ox n}_{RA})~|~\tilde{\rho}_{R^nA^n} \in \mc{S}(R^nA^n), (\exists \sigma_{A^n} \in \mc{S}(A^n)),\tilde{\rho}_{R^nA^n}\leq 2^{2nr} \rho^{\otimes n}_R \otimes \sigma_{A^n}, \tilde{\rho}_{R^n}=\rho^{\otimes n}_R   \}     \\
 \leq &E^{\rm{cat}}(\rho^{\ox n}_{RA},nr)\\
 \leq &E^{\rm{dec}}(\rho^{\ox n}_{RA},nr).
 \end{split}
\end{equation}
We first observe that the infimum in Eq.~(\ref{equ:syfi}) can be restricted to symmetric states. Indeed, given any feasible pair $(\tilde{\rho}_{R^nA^n},\sigma_{A^n})$, we can replace it by its permutation averages. Since both $\rho_{RA}^{\otimes n}$ and $\rho_{R}^{\otimes n}$ are symmetric states, and the fidelity is jointly concave, this averaging does not decrease the fidelity. Moreover, the operator constraint is preserved under permutation averaging. Consequently,
\begin{equation}
\label{Equ:syfi2}
    \begin{split}
        & \inf\{ P(\tilde{\rho}_{R^nA^n}, \rho^{\ox n}_{RA})~|~\tilde{\rho}_{R^nA^n} \in \mc{S}(R^nA^n), (\exists \sigma_{A^n} \in \mc{S}(A^n)),\tilde{\rho}_{R^nA^n}\leq 2^{2nr} \rho^{\otimes n}_R \otimes \sigma_{A^n}, \tilde{\rho}_{R^n}=\rho^{\otimes n}_R   \}     \\
        =& \inf\{ P(\tilde{\rho}_{R^nA^n}, \rho^{\ox n}_{RA})~|~\tilde{\rho}_{R^nA^n} \in \mc{S}_{\rm{sym}}(R^nA^n), (\exists \sigma_{A^n} \in \mc{S}_{\rm{sym}}(A^n)),\tilde{\rho}_{R^nA^n}\leq 2^{2nr} \rho^{\otimes n}_R \otimes \sigma_{A^n}, \tilde{\rho}_{R^n}=\rho^{\otimes n}_R   \}.
    \end{split}
\end{equation}
We further obtain from Lemma~\ref{lem:sym} that 
\begin{equation}
\label{equ:syfi3}
    \begin{split}
       & \inf\{ P(\tilde{\rho}_{R^nA^n}, \rho^{\ox n}_{RA})~|~\tilde{\rho}_{R^nA^n} \in \mc{S}_{\rm{sym}}(R^nA^n), (\exists \sigma_{A^n} \in \mc{S}_{\rm{sym}}(A^n)),\tilde{\rho}_{R^nA^n}\leq 2^{2nr} \rho^{\otimes n}_R \otimes \sigma_{A^n}, \tilde{\rho}_{R^n}=\rho^{\otimes n}_R   \} \\
        \geq & \inf\{ P(\tilde{\rho}_{R^nA^n}, \rho^{\ox n}_{RA})~|~\tilde{\rho}_{R^nA^n} \in \mc{S}_{\rm{sym}}(R^nA^n), \tilde{\rho}_{R^nA^n}\leq v_{n,|A|}2^{2nr} \rho^{\otimes n}_R \otimes \sigma^u_{A^n}, \tilde{\rho}_{R^n}=\rho^{\otimes n}_R   \}.
    \end{split}
\end{equation}
Next, for any $\tau_{R^nA^n} \in \mc{S}_{\rm{sym}}(R^nA^n)$ which satisfies 
\begin{equation}
\label{equ:res}
\tau_{R^n}=\rho_{R}^{\otimes n},~ \tau_{R^nA^n} \leq v_{n,|A|}2^{2nr} \rho_{R}^{\otimes n}\otimes {\sigma^u_{A^n}},
\end{equation}
we have  
\begin{equation}
\label{equ:hol}
\begin{split}
   & F(\rho_{RA}^{\otimes n},\tau_{R^nA^n})\\
    =&\|(\rho_{RA}^{\otimes n})^{\frac{1}{2}} \tau^{\frac{1}{2}}_{R^nA^n}\|_1 \\
    =&\|(\rho_{RA}^{\otimes n})^{\frac{1}{2}}(\rho^{\otimes n}_{R})^{\frac{1}{2}}\otimes(\sigma^u_{A^n})^{\frac{1}{2}} (\sigma^u_{R^n})^{\frac{1-2\alpha}{2\alpha}}\otimes (\sigma^u_{A^n})^{\frac{1-2\alpha}{2\alpha}}(\sigma^u_{R^n})^{\frac{2\alpha-1}{2\alpha}}\otimes (\sigma^u_{A^n})^{\frac{2\alpha-1}{2\alpha}}(\rho_{R}^{\otimes n})^{-\frac{1}{2}}\otimes(\sigma^u_{A^n})^{-\frac{1}{2}}\tau^{\frac{1}{2}}_{R^nA^n}\|_1 \\
    \leq &\|(\rho_{RA}^{\otimes n})^{\frac{1}{2}}(\rho^{\otimes n}_{R})^{\frac{1}{2}}\otimes(\sigma^u_{A^n})^{\frac{1}{2}} (\sigma^u_{R^n})^{\frac{1-2\alpha}{2\alpha}}\otimes (\sigma^u_{A^n})^{\frac{1-2\alpha}{2\alpha}}\|_{2\alpha}\\
    & \times\|(\sigma^u_{R^n})^{\frac{2\alpha-1}{2\alpha}}\otimes (\sigma^u_{A^n})^{\frac{2\alpha-1}{2\alpha}}(\rho_{R}^{\otimes n})^{-\frac{1}{2}}\otimes(\sigma^u_{A^n})^{-\frac{1}{2}}\tau^{\frac{1}{2}}_{R^nA^n}\|_{\frac{2\alpha}{2\alpha-1}}.
\end{split}
\end{equation}
The square of the first factor in Eq.~(\ref{equ:hol}) is given by
\begin{equation}
\label{equ:firfac}
   \left\{\tr \big((\sigma^u_{R^n})^{\frac{1-2\alpha}{2\alpha}}\otimes (\sigma^u_{A^n})^{\frac{1-2\alpha}{2\alpha}}(\rho^{\otimes n}_{R})^{\frac{1}{2}}\otimes(\sigma^u_{A^n})^{\frac{1}{2}} \rho_{RA}^{\otimes n}(\rho^{\otimes n}_{R})^{\frac{1}{2}}\otimes(\sigma^u_{A^n})^{\frac{1}{2}} (\sigma^u_{R^n})^{\frac{1-2\alpha}{2\alpha}}\otimes (\sigma^u_{A^n})^{\frac{1-2\alpha}{2\alpha}} \big)^\alpha 
   \right\}^{\frac{1}{\alpha}}.
\end{equation}
For the second factor, define
$$C_{R^nA^n}=(\rho^{\otimes n}_{R})^{-\frac{1}{2}}\ox (\sigma^u_{A^n})^{-\frac{1}{2}}\tau_{R^nA^n} (\rho^{\otimes n}_{R})^{-\frac{1}{2}}\ox (\sigma^u_{A^n})^{-\frac{1}{2}}.$$ 
By Eq.~(\ref{equ:res}), we have
\begin{equation}
\label{equ:newadd}
C_{R^nA^n} \leq v_{n,|A|}2^{2nr} I_{R^nA^n}.
\end{equation}
As a result,
\begin{equation}
\label{equ:secfac}
\begin{split}
 & \|(\sigma^u_{R^n})^{\frac{2\alpha-1}{2\alpha}}\otimes (\sigma^u_{A^n})^{\frac{2\alpha-1}{2\alpha}}(\rho_{R}^{\otimes n})^{-\frac{1}{2}}\otimes(\sigma^u_{A^n})^{-\frac{1}{2}}\tau^{\frac{1}{2}}_{R^nA^n}\|^{\frac{2\alpha}{2\alpha-1}}_{\frac{2\alpha}{2\alpha-1}}\\
 = &\tr \big(   (\sigma^u_{R^n})^{\frac{2\alpha-1}{2\alpha}}\otimes (\sigma^u_{A^n})^{\frac{2\alpha-1}{2\alpha}} C_{R^nA^n}(\sigma^u_{R^n})^{\frac{2\alpha-1}{2\alpha}}\otimes (\sigma^u_{A^n})^{\frac{2\alpha-1}{2\alpha}}\big)^{\frac{\alpha}{2\alpha-1}} \\
 \leq & \tr \sigma^u_{R^n} \otimes \sigma^u_{A^n} C^{\frac{\alpha}{2\alpha-1}}_{R^nA^n}\\
 =&\tr\sigma^u_{R^n} \otimes \sigma^u_{A^n} C^{\frac{1-\alpha}{2\alpha-1}}_{R^nA^n} C_{R^nA^n} \\
 \leq &v_{n,|A|}^{\frac{1-\alpha}{2\alpha-1}}2^{2nr\frac{1-\alpha}{2\alpha-1}}\tr\sigma^u_{R^n} \otimes \sigma^u_{A^n} C_{R^nA^n} \\
 =&v_{n,|A|}^{\frac{1-\alpha}{2\alpha-1}}2^{2nr\frac{1-\alpha}{2\alpha-1}}\tr(\sigma^u_{R^n} \otimes (\sigma^u_{A^n})^{-\frac{1}{2}}\sigma^u_{A^n} (\sigma^u_{A^n})^{-\frac{1}{2}}(\rho^{\otimes n}_{R})^{-\frac{1}{2}}\tau_{R^nA^n} (\rho^{\otimes n}_{R})^{-\frac{1}{2}} \\
 =&v_{n,|A|}^{\frac{1-\alpha}{2\alpha-1}}2^{2nr\frac{1-\alpha}{2\alpha-1}}\tr\sigma^u_{R^n} (\rho^{\otimes n}_{R})^{-\frac{1}{2}}\tau_{R^n} (\rho^{\otimes n}_{R})^{-\frac{1}{2}} \\
 = &v_{n,|A|}^{\frac{1-\alpha}{2\alpha-1}}2^{2nr\frac{1-\alpha}{2\alpha-1}},
 \end{split}
\end{equation}
where the first inequality follows from the Araki--Lieb--Thirring inequality, and the second inequality is due to Eq.~(\ref{equ:newadd}).

Combining Eq.~(\ref{equ:hol}), Eq.~(\ref{equ:firfac}) and Eq.~(\ref{equ:secfac}), we arrive at
\begin{equation}
\label{equ:evalas}
\begin{split}
    &\log F^2(\rho_{RA}^{\otimes n},\tau_{R^nA^n}) \\
    \leq &\frac{1-\alpha}{\alpha}\big\{\frac{1}{1-\alpha}\log \tr \big((\sigma^u_{R^n})^{\frac{1-2\alpha}{2\alpha}}\otimes (\sigma^u_{A^n})^{\frac{1-2\alpha}{2\alpha}}(\rho^{\otimes n}_{R})^{\frac{1}{2}}\otimes(\sigma^u_{A^n})^{\frac{1}{2}} \rho_{RA}^{\otimes n}(\rho^{\otimes n}_{R})^{\frac{1}{2}}\otimes(\sigma^u_{A^n})^{\frac{1}{2}}\\
    &(\sigma^u_{R^n})^{\frac{1-2\alpha}{2\alpha}}\otimes (\sigma^u_{A^n})^{\frac{1-2\alpha}{2\alpha}} \big)^\alpha 
    +2nr+\log v_{n,|A|}  \big\}\\
    \leq & \frac{1-\alpha}{\alpha}\big\{\frac{1}{1-\alpha}\log \tr \big((\sigma^u_{R^n})^{\frac{1-2\alpha}{2\alpha}}\otimes (\sigma^u_{A^n})^{\frac{1-2\alpha}{2\alpha}}(\rho^{\otimes n}_{R})^{\frac{1}{2}}\otimes(\sigma^u_{A^n})^{\frac{1}{2}} \rho_{RA}^{\otimes n}(\rho^{\otimes n}_{R})^{\frac{1}{2}}\otimes(\sigma^u_{A^n})^{\frac{1}{2}}\\
    &(\sigma^u_{R^n})^{\frac{1-2\alpha}{2\alpha}}\otimes (\sigma^u_{A^n})^{\frac{1-2\alpha}{2\alpha}} \big)^\alpha 
    +2nr  \big\}+\log v_{n,|A|}.
\end{split}
\end{equation}
    Since Eq.~(\ref{equ:evalas}) holds for any  $\tau_{R^nA^n}$ satisfies Eq.~(\ref{equ:res}) and any $\alpha \in (\frac{1}{2},1)$, it also holds for the maximum fidelity over this set.
    Combining this estimation with Eq.~(\ref{equ:syfi}), Eq.~(\ref{Equ:syfi2}) and Eq.~(\ref{equ:syfi3}), we obtain,
    
    \begin{equation}
    \begin{split}
    &E_{sc}^{\rm{dec}}(\rho_{RA},r)\\
    \geq &E_{sc}^{\rm{cat}}(\rho_{RA},r)\\
      \geq  &\lim_{n \rightarrow \infty} \frac{-1}{n}\log \max_{\tau_{R^nA^n} \leq v_{n,|A|}2^{2nr}\rho_{R}^{\otimes 
        n}\otimes\sigma_{A^n}^u, \tau_{R^n}=\rho_R^{\otimes n}} F^2(\tau_{R^nA^n},\rho_{RA}^{\otimes n}) \\
        \geq & \lim_{n \rightarrow \infty}  \sup_{\alpha \in (\frac{1}{2},1)}\frac{1-\alpha}{\alpha}\big\{ \frac{1}{n}\frac{1}{\alpha-1}\log\tr\big((\sigma^u_{R^n})^{\frac{1-2\alpha}{2\alpha}}\otimes (\sigma^u_{A^n})^{\frac{1-2\alpha}{2\alpha}}(\rho^{\otimes n}_{R})^{\frac{1}{2}}\otimes\\
        &(\sigma^u_{A^n})^{\frac{1}{2}} \rho_{RA}^{\otimes n}(\rho^{\otimes n}_{R})^{\frac{1}{2}}\otimes(\sigma^u_{A^n})^{\frac{1}{2}} (\sigma^u_{R^n})^{\frac{1-2\alpha}{2\alpha}}\otimes (\sigma^u_{A^n})^{\frac{1-2\alpha}{2\alpha}} \big)^\alpha-2r\big\}\\
        =&\lim_{n \rightarrow \infty}  \sup_{\alpha \in (\frac{1}{2},1)}\frac{1-\alpha}{\alpha}\big\{\frac{1}{n}  I_{\alpha,n}^{\frac{1-2\alpha}{1-\alpha},*}(R:A)_\rho-2r\big\}.
    \end{split}
    \end{equation}
    
\end{proof}

\section{Applications}
\label{sec:application}

\subsection{Partially smoothed mutual max information}

The partially smoothed mutual max-information $I^\epsilon_{\rm max}(\dot{R}:A)_\rho$ was introduced in subsection~\ref{subsec:opt}. If we regard it as a function of $\epsilon$, its inverse function is defined as
\begin{align}
\begin{split}
\epsilon_{\dot{R}:A}(\rho_{RA},\lambda):&=\min\{ \epsilon~|~I_{\rm{max}}^{\epsilon, \Delta}(\dot{R}:A)_\rho \leq \lambda\} \\
&= \min\{ P(\tilde{\rho}_{RA}, \rho_{RA})~|~\tilde{\rho}_{RA} \in \mc{S}(RA), (\exists \sigma_A \in \mc{S}(A)),\tilde{\rho}_{RA}\leq 2^\lambda \rho_R \otimes \sigma_A, \tilde{\rho}_{R}=\rho_R   \}.
\end{split}
\end{align} 
The partially smoothed mutual max-information satisfies the asymptotic equipartition property, namely,
\begin{equation}
    \lim_{n \rightarrow \infty} \frac{1}{n} I^\epsilon_{\rm max}(\dot{R}^n:A^n)_{\rho^{\otimes n}}=I(R:A)_\rho,
\end{equation}
for every $0<\epsilon<1$. Consequently, when $r<I(R:A)_\rho$, the inverse function $\epsilon_{\dot{R}^n:A^n}(\rho^{\otimes n}_{RA},nr)$
converges to $1$ as $n \rightarrow \infty$. The exponential decay rate of $(1-\epsilon_{\dot{R}^n:A^n}(\rho^{\otimes n}_{RA},nr))$ is referred to as the strong converse exponent of the partially smoothed mutual max-information, defined by
\begin{equation}
    E_{sc}^{\rm{par}}(\rho_{RA},r):=\lim_{n \rightarrow \infty} \frac{-1}{n} \log\big (1-\epsilon_{\dot{R}^n:A^n}(\rho^{\otimes n}_{RA},nr)\big).
\end{equation}
In this subsection, we determine the exact expression of this strong converse exponent. Our result is stated in the following corollary.
\begin{corollary}
For any $\rho_{RA} \in \mc{S}(RA)$ and $r>0$, we have 
\begin{equation}
    E_{sc}^{\rm{par}}(\rho_{RA},r)=\lim_{n \rightarrow \infty}\sup_{\alpha\in(\frac{1}{2},1)}\frac{1-\alpha}{\alpha} \{\frac{1}{n}I^{\frac{1-2\alpha}{1-\alpha},*}_{\alpha,n}(R:A)_\rho-r  \}=\sup_{\alpha\in(\frac{1}{2},1)}\frac{1-\alpha}{\alpha} \{ \mc{I}_\alpha(R;A)_\rho-r  \},
    \end{equation}
where $ \mc{I}_\alpha(R;A)_\rho$ denotes the club-sandwiched R\'enyi mutual information defined in Remark~\ref{rem:relation}.

\end{corollary}

\begin{proof}
The optimality part is implicitly in the argument establishing the optimality part of Theorem~\ref{thm:main}. The achievability part follows by combining Lemma~\ref{lem:revrel} with the achievability part of Theorem~\ref{thm:main}. The second equality has been established in Remark~\ref{rem:relation}.

\end{proof}

\subsection{Quantum state merging}

Let $\rho_{ABR}$ be a tripartite pure state, where Alice, Bob and a Referee hold system $A$, $B$ and $R$ respectively.
Quantum state merging is the task of transferring the quantum information contained in Alice's system $A$ to Bob, with the goal of reproducing the original tripartite state while preserving its correlations with the referee's system $R$.

A quantum state merging protocol consists of the following resources and operations: Alice and Bob share a bipartite entangled pure state $\psi_{A'B'}$; Alice performs a local operation on systems $AA'$, sends classical information to Bob, and Bob then performs a local operation on his systems to recover the system $A$ and $B$. The performance of such a protocol is quantified by the purified distance between the initial state $\rho_{ABR}$ and the final state. In this work, we take the number of classical bits communicated from Alice to Bob as the cost of the protocol.

For any $r>0$, we denote by $E^{\rm{merg}}(\rho_{ABR},r)$ the minimum achievable performance among all quantum state merging protocols whose communication cost does not exceed $r$, namely,
\begin{equation}
   E^{\rm{merg}}(\rho_{ABR},r):=\min P(\mc{M}(\rho_{ABR},\rho_{ABR}), 
\end{equation}
where the minimization is over all possible quantum state protocol $\mc{M}$ whose communication cost is bound by $r$. 

It has been established that, whenever $r<I(R:A)_\rho$, the optimal performance $E^{\rm{merg}}(\rho^{\otimes n}_{ABR},nr)$ converges to $1$ exponentially fast, The corresponding exponential decay rate is referred to as the strong converse exponent of quantum state merging, defined as
\[
E_{sc}^{\rm{merg}}(\rho_{ABR},r):=\lim_{n \rightarrow \infty} \frac{-1}{n} \big(1-E^{\rm{merg}}(\rho^{\otimes n}_{ABR},nr)\big).
\]

In \cite[Proposition~11]{Li_2024}, the authors establish the following exact equality between the optimal performances of catalytic quantum information decoupling and quantum state merging.

\begin{proposition}
\label{prop:rela}
    For any pure state $\rho_{ABR} \in \mc{S}(ABR)$ and $r>0$, we have
    \begin{equation}
        E^{\rm{merg}}(\rho_{ABR},2r)=E^{\rm{cat}}(\rho_{AR},r).
    \end{equation}
\end{proposition}

Combining Proposition~\ref{prop:rela}, Theorem~\ref{thm:main} and Remark~\ref{rem:relation}, we immediately obtain the following exact expression for the strong converse exponent of quantum state merging.

\begin{corollary}
    For any pure state $\rho_{ABR} \in \mc{S}(ABR)$ and $r>0$,
    \begin{equation}
        E_{sc}^{\rm{merg}}(\rho_{ABR},r)=\lim_{n \rightarrow \infty}\sup_{\alpha\in(\frac{1}{2},1)}\frac{1-\alpha}{\alpha} \{\frac{1}{n}I^{\frac{1-2\alpha}{1-\alpha},*}_{\alpha,n}(R:A)_\rho-r  \}=\sup_{\alpha\in(\frac{1}{2},1)}\frac{1-\alpha}{\alpha} \{ \mc{I}_\alpha(R;A)_\rho-r  \}.
    \end{equation}

\end{corollary}

\section{Conclusion}
\label{sec:conclu}
In this work, we establish the exact strong converse exponents of both quantum information decoupling and catalytic quantum information decoupling. As applications of our main results, we further derive the exact strong converse exponents of partially smoothed mutual max-information and quantum state merging. These tasks and information quantities play fundamental roles in quantum information theory and underpin the development of various quantum information processing protocols. We therefore expect that our results will find further applications in the study of quantum information theory.

Our results admit both regularized and single-letter characterizations in terms of R\'enyi information quantities. In particular, we establish an equivalence between the regularized information quantity arising in our analysis and the single-letter club-sandwiched R\'enyi mutual information introduced by George et al. in an independent and concurrent work~\cite{george2026renyiquantumconditionalmutual}.

Another important direction for future research concerns the choice of distance measure used to quantify the performance of quantum information processing tasks. Throughout this work, we adopt the purified distance. It is therefore natural to investigate the corresponding asymptotic behavior when alternative distance measures, such as the trace distance, are employed. So far, relatively little is known about the performance of these tasks under the trace distance, and a comprehensive large-deviation analysis is still lacking. Developing suitable mathematical tools for this setting and establishing the corresponding exact large-deviation characterizations remain important open problems.

\section*{Acknowledgments}

The author is supported by the Deutsche Forschungsgemeinschaft (DFG)  under the Walter Benjamin programme YA 1179/1-1, in part by the Alexander von Humboldt Foundation, and in part by the DFG under Germany’s Excellence Strategy: Cluster of Excellence ``Matter and  Light for Quantum Computing'' (ML4Q) EXC 2004/2-390534769.

\vspace{3ex}
\noindent \textbf{Use of artificial intelligence.}  During the preparation of this manuscript, OpenAI Codex with ChatGPT 6 Astra was used to assist with language refinement and improve the presentation of mathematical arguments. All mathematical results and proofs were developed by the author. The author takes full responsibility for the content and conclusions of this manuscript.

\section{Appendix}

\subsection{Auxiliary Lemmas}

\begin{lemma}
\label{lem:compr}
    For any $m\in \mathbb{N}$, $\tilde{\rho}_{R^mA^m} \in \mc{S}_{\rm{sym}}(R^mA^m)$ and $r \in \mathbb{R}$, we have
    \begin{equation}
    \begin{split}
       & \sup_{\alpha\in(\frac{1}{2},1)}
           \frac{1-\alpha}{\alpha} \big\{I_\alpha^{\flat,\frac{1-2\alpha}{1-\alpha}} (R^m:A^m)_{\tilde{\rho}}-mr   \big\} \\
     \leq & \sup_{\alpha\in (\frac{1}{2},1)}\frac{1-\alpha}{\alpha} \{ \frac{1}{\alpha-1} \log \Pi_{\tilde{\rho}_{R^mA^m}} e^{H(\tilde{\rho}_{R^mA^m},\alpha)}-mr     \}+\log v_{m,|R|}v_{m,|A|},
    \end{split}
    \end{equation}
    where 
    \begin{equation}
        \begin{split}
           H(\tilde{\rho}_{R^mA^m},\alpha):=&\alpha \log \tilde{\rho}_{R^mA^m}+(1-2\alpha)\Pi_{\tilde{\rho}_{R^mA^m}}(\log \sigma_{R^m}^u\otimes \sigma_{A^m}^u)\Pi_{\tilde{\rho}_{R^mA^m}}\\
            &+\alpha\Pi_{\tilde{\rho}_{R^mA^m}}(\log\tilde{\rho}_{R^m}\otimes \sigma_{A^m}^u)\Pi_{\tilde{\rho}_{R^mA^m}}.
        \end{split}
    \end{equation}

\end{lemma}

\begin{proof}
By the Gibbs variational formula, we have
\begin{equation}
\label{equ:lemmain1}
    \begin{split}
       & \sup_{\alpha\in (\frac{1}{2},1)}\frac{1-\alpha}{\alpha} \{ \frac{1}{\alpha-1} \log e^{H(\tilde{\rho}_{R^mA^m},\alpha)}-mr     \} \\
            =&\sup_{\alpha\in (\frac{1}{2},1)}\frac{1-\alpha}{\alpha} \{ \frac{1}{1-\alpha} \inf_{\tau_{R^mA^m} \in \mc{S}(R^mA^m)}(\tr\tau_{R^mA^m}\log \tau_{R^mA^m}-\alpha\tr\tau_{R^mA^m} \log \tilde{\rho}_{R^mA^m}\\
           & -(1-2\alpha)\tr\tau_{R^mA^m}\log\sigma_{R^m}^u\otimes \sigma_{A^m}^u
            -\alpha\tr\tau_{R^mA^m} \log \tilde{\rho}_{R^m} \otimes\sigma_{A^m}^u)-mr   \}.
    \end{split}
\end{equation}
Since $\tilde{\rho}_{R^mA^m}$, $\sigma_{R^m}^u\otimes \sigma_{A^m}^u$, $\tilde{\rho}_{R^m}\otimes \sigma_{A^m}^u$
are symmetric states, the linear terms in the objective function of Eq.~(\ref{equ:lemmain1}) remain unchanged under permutation averaging. Moreover, by the concavity of the von Neumann entropy, permutation averaging can only decrease
$\tr\tau_{R^mA^m}\log \tau_{R^mA^m}$. Consequently, the infimum in Eq.~(\ref{equ:lemmain1}) can be restricted to symmetric states, yielding 
\begin{equation}
\label{equ:last2}
    \begin{split}
         & \sup_{\alpha\in (\frac{1}{2},1)}\frac{1-\alpha}{\alpha} \{ \frac{1}{\alpha-1} \log e^{H(\tilde{\rho}_{R^mA^m},\alpha) }-mr     \} \\
            =&\sup_{\alpha\in (\frac{1}{2},1)}\frac{1-\alpha}{\alpha} \{ \frac{1}{1-\alpha} \inf_{\tau_{R^mA^m}\in \mc{S}_{sym}(R^mA^m)}(\tr\tau_{R^mA^m}\log \tau_{R^mA^m}-\alpha\tr\tau_{R^mA^m} \log \tilde{\rho}_{R^mA^m}\\
            &-(1-2\alpha)\tr\tau_{R^mA^m}\log\sigma_{R^m}^u\otimes \sigma_{A^m}^u-\alpha\tr\tau_{R^mA^m} \log \tilde{\rho}_{R^m}\otimes\sigma_{A^m}^u) -mr  \} \\
             =&\sup_{\alpha\in (\frac{1}{2},1)}\inf_{\tau_{R^mA^m}\in \mc{S}_{sym}(R^mA^m)}\frac{1-\alpha}{\alpha} \{ \frac{1}{1-\alpha}(\alpha D(\tau_{R^mA^m}\|\tilde{\rho}_{R^mA^m})+(1-2\alpha) D(\tau_{R^mA^m}\|\sigma_{R^m}^u\otimes \sigma_{A^m}^u)\\
             &+\alpha D(\tau_{R^mA^m}\|\tilde{\rho}_{R^m}\otimes \sigma_{A^m}^u))-mr\}
    \end{split}
\end{equation}
By lemma~\ref{lem:sym}, for any $\tau_{R^mA^m} \in \mc{S}_{\rm{sym}}(R^mA^m)$, we have
\[
D(\tau_{R^mA^m}\|\sigma_{R^m}^u\otimes \sigma_{A^m}^u) \leq D(\tau_{R^mA^m}\|\tau_{R^m}\otimes \tau_{A^m}) +\log v_{m,|R|}+\log v_{m,|A|}.
\]
Hence, Eq.~(\ref{equ:last2}) can be further lower bounded as 
    \begin{equation}
        \begin{split}
           & \sup_{\alpha\in (\frac{1}{2},1)}\frac{1-\alpha}{\alpha} \{ \frac{1}{\alpha-1} \log e^{H(\tilde{\rho}_{R^mA^m},\alpha) }-mr     \} \\
            \geq &\sup_{\alpha\in (\frac{1}{2},1)}\inf_{\tau_{R^mA^m}\in \mc{S}_{\rm{sym}}(R^mA^m)}\frac{1-\alpha}{\alpha} \{ \frac{1}{1-\alpha}(\alpha D(\tau_{R^mA^m}\|\tilde{\rho}_{R^mA^m})+(1-2\alpha) D(\tau_{R^mA^m}\|\tau_{R^m}\otimes \tau_{A^m})\\
            &+\alpha D(\tau_{R^mA^m}\|\tilde{\rho}_{R^m}\otimes \tau_{A^m})+(1-2\alpha)\log v_{m,|R|}v_{m,|A|})-mr\} \\
            =&\sup_{\alpha\in (\frac{1}{2},1)}\inf_{\tau_{R^mA^m}\in \mc{S}_{\rm{sym}}(R^mA^m)}
            \{D(\tau_{R^mA^m}\|\tilde{\rho}_{R^mA^m})+D(\tau_{R^m}\|\tilde{\rho}_{R^m})+\frac{1-\alpha}{\alpha}(I(R^m:A^m)_\tau-mr)\\
            &+\frac{1-2\alpha}{\alpha}\log v_{m,|R|}v_{m,|A|}\}\\
            \geq&\sup_{\alpha\in (\frac{1}{2},1)}\inf_{\tau_{R^mA^m}\in \mc{S}_{\rm{sym}}(R^mA^m)}
            \{D(\tau_{R^mA^m}\|\tilde{\rho}_{R^mA^m})+D(\tau_{R^m}\|\tilde{\rho}_{R^m})+\frac{1-\alpha}{\alpha}(I(R^m:A^m)_\tau-mr)\\
            &-\log v_{m,|R|}v_{m,|A|}\} \\
            =&\inf_{\tau_{R^mA^m}\in \mc{S}_{\rm{sym}}(R^mA^m)}
            \{D(\tau_{R^mA^m}\|\tilde{\rho}_{R^mA^m})+D(\tau_{R^m}\|\tilde{\rho}_{R^m})+|I(R^m:A^m)_\tau-mr|^+\}-\log v_{m,|R|}v_{m,|A|}  \\
            \geq& \sup_{\alpha\in(\frac{1}{2},1)}
           \frac{1-\alpha}{\alpha} \big\{I_\alpha^{\flat,\frac{1-2\alpha}{1-\alpha}} (R^m:A^m)_{\tilde{\rho}}-mr   \big\}-\log v_{m,|R|}v_{m,|A|},
        \end{split}
    \end{equation}
where in the last equality, Sion's minimax theorem is applied, and the last inequality follows from Proposition~\ref{pro:var}.
\end{proof}

The following Lemmas are from~\cite[Lemma A.2]{tomamichel2013frameworknonasymptoticquantuminformation}, \cite[Lemma 30]{li2024operationalinterpretationsandwichedrenyi} and \cite[Lemma 31]{li2024operationalinterpretationsandwichedrenyi}, respectively.
\begin{lemma}
\label{lem:opein}
Let $M_{AB} \in \mc{P}(AB)$. Then, $M_{AB} \leq |A| I_A \ox M_B$.
\end{lemma}
 
\begin{lemma}
\label{lem:appen1}
Let $\rho, \sigma\in\mc{P}(\mc{H})$, and let $\mc{H}=\bigoplus_{i\in \mc{I}}\mc{H}_i$ decompose into a set of mutually orthogonal subspaces $\{\mc{H}_i\}_{i\in \mc{I}}$. Suppose that $\sigma=\sum\limits_{i \in \mc{I}} \sigma_i$ with $\supp(\sigma_i)\subseteq \mc{H}_i$. Then
\begin{equation}
F\left(\sum_{i \in \mc{I}} \Pi_i \rho \Pi_i, \sigma\right) \leq \sqrt{|\mc{I}|} F(\rho, \sigma),
\end{equation}
where $\Pi_i$ is the projection onto $\mc{H}_i$.
\end{lemma}

\begin{lemma}
\label{lem:fidelity-re}
Let $\rho, \sigma, \tau \in\mc{S}(\mc{H})$ be any quantum states. Then we have
\begin{equation}\label{eq:fid-re}
-\log F^2(\rho,\sigma) \leq D(\tau\|\rho) + D(\tau\|\sigma).
\end{equation}
\end{lemma}

\begin{lemma}
\label{lem:monohash}
Let $\rho_{RAB} \in \mc{S}(RAB)$ nd $0\leq \epsilon \leq 1$. Then
\begin{equation}
    I^\epsilon_{\rm{max}}(\dot{R}:AB)_\rho \leq  I^\epsilon_{\rm{max}}(\dot{R}:B)_\rho +2\log|A|.
\end{equation}
\end{lemma}

\begin{proof}
    Let $\tilde{\rho}_{RB} \in \mc{S}(RB)$ be arbitrary state satisfying
    \begin{equation}
    \label{equ:lemres}
    P(\rho_{RB},\tilde{\rho}_{RB})\leq \epsilon,~\tilde{\rho}_R=\rho_R.
    \end{equation}
Set $$\lambda=I_{\rm{max}}(R:B)_{\tilde{\rho}}.$$ 
By the definition of the max-information, there exists $\sigma_B \in \mc{S}(B)$ such that 
\begin{equation}
    \tilde{\rho}_{RB} \leq 2^\lambda \rho_R \ox \sigma_B.
\end{equation}
By Uhlmann's theorem, there exists an extension $\tilde{\rho}_{RAB}$ of $\tilde{\rho}_{RB}$ such that
\[
P(\rho_{RAB},\tilde{\rho}_{RAB}) \leq \epsilon.
\]
Moreover, applying Lemma~\ref{lem:opein}, we obtain
\begin{equation}
\label{equ:lastl}
    \tilde{\rho}_{RAB} \leq |A|^2 \tilde{\rho}_{RB}\ox \frac{I_A}{|A|}\leq |A|^2 2^\lambda \rho_{R}\ox \sigma_B \ox \frac{I_A}{|A|}.
\end{equation}
Eq.~(\ref{equ:lastl}) implies that 
\begin{equation}
\label{equ:lsatlem}
  I^\epsilon_{\rm{max}}(\dot{R}:AB)_\rho \leq I_{\rm{max}}(\dot{R}:AB)_{\tilde{\rho}}\leq 2\log|A|+I_{\rm{max}}(R:B)_{\tilde{\rho}}.
\end{equation}
Since $\tilde{\rho}_{RB}$ is arbitrary subject to Eq.~(\ref{equ:lemres}), taking the infimum over all such states yields
\begin{equation}
  I^\epsilon_{\rm{max}}(\dot{R}:AB)_\rho \leq 2\log|A|+I^\epsilon_{\rm{max}}(\dot{R}:B)_{\rho}.
\end{equation}
\end{proof}

\bibliography{ref.bib}

\end{document}